\documentclass[pdflatex,sn-mathphys-num]{sn-jnl}

\usepackage{graphicx}%
\usepackage{multirow}%
\usepackage{amsmath,amssymb,amsfonts}%
\usepackage{amsthm}%
\usepackage{mathrsfs}%
\usepackage[title]{appendix}%
\usepackage{xcolor}%
\usepackage{textcomp}%
\usepackage{manyfoot}%
\usepackage{booktabs}%
\usepackage{algorithm}%
\usepackage{algorithmicx}%
\usepackage{algpseudocode}%
\usepackage{listings}%
\usepackage{amsmath}
\usepackage{array}         
\usepackage{booktabs}       
\usepackage{multirow}      
\usepackage{enumitem}
\usepackage{subcaption}
\usepackage{dsfont}
\usepackage{graphicx}
\usepackage[T1]{fontenc}

\theoremstyle{thmstyleone}%
\theoremstyle{thmstyletwo}%

\theoremstyle{thmstylethree}%

\begin{document}

\title[Article Title]{Toward Realistic Cybersecurity Evaluation in IEC 61850 Digital Substations: A Benchmark Dataset}

\author[1]{\fnm{Hossein} \sur{Shokouhinejad}}

\author[1]{\fnm{Kwasi} \sur{Boakye-Boateng}}

\author[1]{\fnm{Franklin} \sur{Oduro}}

\author[1]{\fnm{Quazi} \sur{Mahfuza Tasnim Mohona}}

\author[1]{\fnm{Shabnam} \sur{Saderi Oskouei}}

\author[1]{\fnm{Samaneh} \sur{Bidabadi}}

\author[1]{\fnm{Mustafa} \sur{Kamal Taqi}}

\author[1]{\fnm{Ali A.} \sur{Ghorbani}}

\affil*[1]{\orgdiv{University of New Brunswick}, \orgname{Faculty
 of Computer Science}, \orgaddress{\street{3 Bailey Dr.}, \city{Fredericton}, \postcode{E3B5A3}, \state{New Brunswick}, \country{Canada}}}

\abstract{The increasing adoption of IEC 61850-based digital substations has improved interoperability, automation, and operational efficiency in modern power systems. However, the extensive integration of communication networks and intelligent electronic devices has also expanded the cyberattack surface of critical power infrastructure. Despite significant advances in intrusion detection and cyber-physical security research, the availability of realistic and publicly reproducible datasets remains limited, hindering the development and evaluation of effective cybersecurity solutions. This paper presents a benchmark dataset generated from a laboratory-scale IEC 61850 digital substation testbed that incorporates industry-grade devices across process, bay, and station levels. The testbed includes multi-vendor intelligent electronic devices, process-level sampled value communications, GOOSE-based protection coordination, and MMS-based supervisory control interactions. The dataset captures normal operating conditions, power system fault events, and multiple cyberattack scenarios aligned with the MITRE ATT\&CK framework for Industrial Control Systems, including False Data Injection, Replay, and Denial-of-Service attacks targeting the SV protocol. More than 10 million labeled SV samples were collected together with synchronized GOOSE and MMS traffic traces. To demonstrate the utility of the dataset, several machine learning and deep learning models, including Naive Bayes, Decision Tree, XGBoost, MLP, and LSTM networks, were evaluated on a six-class classification task. The proposed dataset provides a realistic benchmark for cybersecurity research in IEC 61850 environments and supports the development and evaluation of advanced data-driven protection mechanisms for digital substations.}


\maketitle

\section{Introduction}

The modernization of power systems toward smart grids and digital substations has significantly increased the integration of information and communication technologies, networked automation, and interoperable communication protocols within power infrastructures. Standards such as IEC 61850 have enabled efficient, vendor-independent communication and advanced monitoring, protection, and control capabilities in substations, thereby improving operational efficiency, flexibility, and scalability~\cite{08}. However, the growing interconnectivity between cyber and physical components has also expanded the attack surface of these critical infrastructures, exposing them to sophisticated cyber threats targeting operational technology (OT) environments~\cite{09,10}. 

Recent incidents further demonstrate the increasing threat to OT environments. In July 2026, cyberattacks targeted more than 30 water systems in Minnesota and several utilities in Michigan, disrupting monitoring and control systems and causing operational impacts such as loss of water pressure and localized flooding \cite{OT_US_Water_2026}. In January 2026, an attacker used generative AI tools to identify and target industrial infrastructure at a Mexican water utility, highlighting the emerging role of AI in facilitating OT attacks \cite{OT_Mexico_AI_2026}. In December 2025, attackers compromised OT systems at a Polish combined heat and power facility and manipulated industrial controllers \cite{OT_Poland_2025}. Similarly, a 2025 cyberattack on a Norwegian dam resulted in unauthorized manipulation of a floodgate, releasing approximately 500 liters of water per second for several hours \cite{OT_Norway_2025}. These incidents highlight the increasing capability of cyberattacks to directly affect physical processes in critical infrastructure.
Consequently, ensuring the cybersecurity, resilience, and trustworthiness of smart grid substations has become a critical research priority~\cite{11}. This challenge has motivated extensive research into threat modeling, intrusion detection systems, explainable artificial intelligence-based security mechanisms, and comprehensive cyber-physical protection frameworks to safeguard modern power systems against emerging cyber threats~\cite{12,13,14,15}.

The development and reliable evaluation of cybersecurity solutions for digital substations, including intrusion-detection systems, anomaly-detection frameworks, and machine-learning-based security analytics, depend critically on access to realistic, representative, and well-labelled datasets. However, obtaining high-quality datasets from operational power systems remains challenging due to security, privacy, and safety concerns. Moreover, establishing realistic digital substation laboratory testbeds requires substantial investment in specialized protection, communication, and measurement equipment, making such facilities inaccessible to many researchers. Therefore, publicly available datasets collected from realistic testbed environments can provide a valuable resource for advancing cybersecurity research without requiring researchers to establish costly experimental infrastructures. As a result, many existing studies rely on synthetic traffic, simulation environments, or datasets that focus on a limited subset of substation protocols and attack scenarios.

Biswas et al. \cite{18} presented one of the early IEC 61850-oriented cybersecurity datasets by synthesizing GOOSE communication for a distribution substation. Their dataset represents normal operation, electrical protection scenarios under different disturbances, and several cyberattack scenarios. Although the work provides useful traces for studying the interaction between protection events and malicious GOOSE traffic, the dataset is synthesized and focuses exclusively on GOOSE communication rather than the broader set of IEC 61850 protocols.
Ustun et al. \cite{20} shifted the focus toward the IEC 61850 SV protocol and developed a machine learning-based intrusion detection approach capable of distinguishing legitimate electrical disturbances from false data injection attacks. Their experiments include both symmetric and asymmetric power-system faults, making the work particularly relevant for separating legitimate physical disturbances from malicious manipulation of SV measurements. Nevertheless, the communication data are obtained from a simulated power-system environment and the study concentrates specifically on SV traffic.
Wang et al. \cite{21} developed a software-based simulation testbed for investigating insider attacks against GOOSE communication. Their dataset includes normal operating conditions, non-malicious emergency conditions such as short-circuit faults, and malicious scenarios occurring during both normal and emergency operation. A total of 31 datasets were generated, and eight GOOSE attack scenarios were considered for each of two IEDs, including message injection and message modification attacks. The work also introduced detailed packet and sequence labeling and combined GOOSE network features with physical measurements. However, the dataset is generated using a software-based simulated environment and its communication analysis is centered on GOOSE.

Quincozes et al. \cite{22} addressed the scarcity of reproducible IEC 61850 datasets through ERENO, a synthetic traffic-generation framework specifically designed for digital-substation cybersecurity research. The framework generates IEC 61850 traffic containing SV and GOOSE information and provides eight use cases consisting of normal traffic and seven common attack scenarios. An important feature of ERENO is the combination of network-level and electrical-domain information, allowing relationships between GOOSE events and SV measurements to be considered during intrusion detection. However, both the electrical signals and IEC 61850 communication are generated through simulation and synthetic traffic-generation mechanisms rather than obtained from a physical substation testbed.
Boeding et al. \cite{23} moved toward greater experimental realism by developing a physical OT testbed containing commercial IEDs from different manufacturers. Their study evaluates the behavior and recovery characteristics of physical IEDs subjected to established GOOSE attacks, including Denial-of-Service (DoS), Replay, and False Data Injection (FDI) attacks. This hardware-oriented approach provides valuable insight into the actual response of commercial protection devices under cyberattack. However, the work is primarily an experimental evaluation of GOOSE vulnerabilities and device behavior rather than a comprehensive, labeled multi-protocol dataset for machine learning and IDS benchmarking.
Efiong et al. \cite{24} proposed a contrived cybersecurity dataset generated using a fully virtual substation automation testbed. Their environment incorporates IEC 61850 communication, particularly GOOSE and MMS, together with additional industrial protocols, and provides normal and anomalous traffic for evaluating deep learning-based intrusion detection approaches. The work expands protocol coverage compared with studies focusing exclusively on GOOSE or SV; however, its traffic is generated within a fully virtual environment rather than captured from physical protection and automation devices.

Eynawi et al. \cite{25} generated cybersecurity datasets using a hardware-based substation environment at the KASTEL Security Lab Energy. Their work targets both SV and MMS and considers several cyber-physical attacks, including injection, replay, time-delay, and data-modification attacks. The resulting datasets were used to investigate feature-selection methods for machine learning-based intrusion detection and were made publicly available together with network traffic captures. This study therefore provides an important hardware-based contribution involving more than one IEC 61850 protocol. Nevertheless, SV and MMS are treated as protocol-specific datasets, and GOOSE communication is not included in the generated dataset.
Guti'errez Mlot et al. \cite{27} provided a broader dataset combining operational network traffic collected from two real electrical substations with cyberattack traces produced in controlled laboratory testbeds. The dataset includes raw packet captures and processed network flows and covers IEC 61850 as well as IEC 60870-5-104, NTP, and PTP. The laboratory experiments include attacks such as DoS, packet flooding, fuzzing, replay, packet starvation, port scanning, and person-in-the-middle attacks. This work represents a step toward realistic substation cybersecurity datasets because part of the benign traffic originates from operational substations. However, the normal operational traces and cyberattack traces originate from different environments, with the attacks generated separately in laboratory testbeds rather than executed on the operational substations from which the benign traffic was collected.

More recently, de Oliveira et al. \cite{15} generated an IEC 61850 cybersecurity dataset using a Real-Time Digital Simulator (RTDS) connected to a physical IED in a hardware-in-the-loop (HIL) configuration. The captured traffic contains both SV and GOOSE communication and includes legitimate normal operation, electrical fault events, and four GOOSE-targeted attacks: masquerade, replay, message injection, and poisoning. The authors captured malicious traffic in real time together with legitimate communication and labeled individual network frames for subsequent machine learning analysis. Although this approach achieves a higher degree of realism through HIL implementation and synchronized SV/GOOSE communication, the attack scenarios and packet-level classification remain focused on the GOOSE protocol, while MMS communication is not included.

Collectively, these studies demonstrate progress toward realistic IEC 61850 cybersecurity datasets, ranging from synthesized and software-simulated environments to dedicated hardware-based and HIL testbeds and, more recently, traffic collected from operational substations. Nevertheless, as summarized in Table~\ref{tab:dataset_comparison}, important limitations remain in terms of simultaneous coverage of the principal IEC 61850 protocols, representation of legitimate physical faults and cyberattacks within the same experimental environment, and fine-grained labeling. In particular, existing datasets typically concentrate on either GOOSE or SV, generate different protocol datasets independently, or combine operational benign traffic with attack traffic produced in separate laboratory environments. These limitations motivate the development of a dataset that captures synchronized SV, GOOSE, and MMS communication from the same physical digital-substation testbed during normal operation, multiple physical fault scenarios, and controlled cyberattack experiments, while providing packet-level multiclass annotations.

\begin{table*}[!t]
\centering
\caption{Comparison of IEC 61850 cybersecurity datasets and experimental studies.}
\label{tab:dataset_comparison}
\scriptsize
\setlength{\tabcolsep}{3.5pt}
\renewcommand{\arraystretch}{1.25}

\resizebox{\textwidth}{!}{%
\begin{tabular}{lcccccccccccc}
\hline
\textbf{Reference} &
\textbf{Testbed} &
\textbf{SV} &
\textbf{GOOSE} &
\textbf{MMS} &
\textbf{\shortstack{Simultaneous\\Capture}} &
\textbf{\shortstack{Fault\\Scenarios}} &
\textbf{\shortstack{Attack\\Target}} &
\textbf{\shortstack{Per-Packet\\Labeling}} &
\textbf{PCAP} &
\textbf{\shortstack{Extracted\\Features}} &
\textbf{\shortstack{Publicly\\available?}} \\
\hline

de Oliveira et al. \cite{15} &
HIL &
\checkmark &
\checkmark &
$\times$ &
\checkmark &
\checkmark &
GOOSE &
$\times$ &
\checkmark &
\checkmark &
\checkmark
\\

Biswas et al. \cite{18} &
Synthetic &
$\times$ &
\checkmark &
$\times$ &
$\times$ &
\checkmark &
GOOSE &
$\times$ &
\checkmark &
-- &
\checkmark  \\

Ustun et al. \cite{20} &
Simulation &
\checkmark &
$\times$ &
$\times$ &
$\times$ &
\checkmark &
SV &
-- &
-- &
-- &
$\times$  \\

Wang et al. \cite{21} &
Simulation &
$\times$ &
\checkmark &
$\times$ &
$\times$ &
\checkmark &
GOOSE &
$\times$  &
\checkmark &
\checkmark &
\checkmark \\

Quincozes et al. \cite{22} &
Synthetic &
\checkmark &
\checkmark &
$\times$ &
\checkmark &
\checkmark &
GOOSE &
\checkmark &
$\times$ &
\checkmark &
\checkmark \\

Boeding et al. \cite{23} &
Physical &
$\times$ &
\checkmark &
$\times$ &
$\times$ &
$\times$ &
GOOSE &
-- &
-- &
-- &
$\times$  \\

Efiong et al. \cite{24} &
Simulation &
$\times$ &
\checkmark &
\checkmark &
-- &
$\times$ &
-- &
-- &
\checkmark &
\checkmark &
$\times$ \\

Eynawi et al. \cite{25} &
Physical &
\checkmark &
$\times$ &
\checkmark &
$\times$ &
\checkmark &
SV/MMS &
\checkmark &
\checkmark &
\checkmark &
\checkmark
\\

Guti\'errez Mlot et al. \cite{27} &
Real/Simulation &
\checkmark &
\checkmark &
$\times$ &
\checkmark &
\checkmark &
SV/GOOSE &
$\times$ &
\checkmark &
\checkmark &
\checkmark \\

\textbf{Proposed dataset} &
\textbf{Physical} &
\checkmark &
\checkmark &
\checkmark &
\checkmark &
\checkmark &
\textbf{SV} &
\checkmark &
\checkmark &
\checkmark &
\checkmark \\

\hline
\end{tabular}%
}

\vspace{1mm}
\begin{minipage}{0.98\textwidth}
\footnotesize
\textit{Notation:} \checkmark: supported/included;
$\times$: not included;
--: not explicitly reported or not applicable.
\end{minipage}

\end{table*}

To address this gap, this paper presents a comprehensive cybersecurity dataset generated from a realistic IEC 61850 digital substation testbed incorporating industry-grade devices from multiple vendors across the process, bay, and station levels. The main contributions of this work are summarized as follows:

\begin{itemize}
\item A realistic physical digital substation testbed is employed, incorporating commercial IEDs, RTUs, HMIs, industrial switches, synchronization equipment, and an OMICRON CMC-850, rather than relying solely on software-based simulation environments.

\item Synchronized SV, GOOSE, and MMS communications are captured from the same testbed during normal operation and multiple electrical fault conditions, providing a representative view of IEC 61850 substation communications.

\item Multiple process-level cyberattack scenarios targeting SV communications are implemented and mapped to the MITRE ATT\&CK framework for Industrial Control Systems (ICS), enabling the analysis of cyber-physical attacks against process bus communications.

\item Each cyberattack scenario is experimentally validated on the physical testbed using protection IEDs from different vendors, providing insight into vendor-specific responses and the real-world impact of cyberattacks on protection functionalities.

\item A large-scale labeled SV dataset containing more than 10 million samples is provided, supporting anomaly detection and multi-class attack classification and offering a realistic benchmark for the development and evaluation of machine learning (ML) and deep learning (DL) cybersecurity solutions for IEC 61850-enabled digital substations.

\end{itemize}

The remainder of this paper is organized as follows. Section~\ref{sec:Background on the IEC 61850 Standard} presents background information on the IEC 61850 standard, including its architecture and major communication protocols. Section~\ref{sec:Testbed and Data Collection} describes the developed digital substation testbed, the implemented operational and cyberattack scenarios, and the data collection methodology. Section~\ref{sec:Experiments and Evaluations} presents the experimental setup and performance evaluation of various ML and DL models using the proposed dataset. Section~\ref{sec:Limitations and Future Directions} discusses the limitations of the current work and outlines future research directions. Finally, Section~\ref{sec:conclusion} concludes the paper and summarizes the main findings and contributions.

\section{Background on the IEC 61850 Standard}\label{sec:Background on the IEC 61850 Standard}
Traditional substation automation protocols primarily focused on establishing communication mechanisms between hard wired electrical equipment and supervisory monitoring or control systems~\cite{01}. However, these legacy approaches often suffered from limited interoperability, vendor dependency, and complex integration processes. To address these limitations, the IEC 61850 standard was introduced with several key objectives, including interoperability among multi vendor devices, long term scalability and stability, and simplified system engineering and configuration. In addition to defining standardized data models and communication services, IEC 61850 also specifies network architectures, communication protocols, object oriented data modeling, and substation topologies such as redundant LAN and ring based configurations. These capabilities enable efficient information exchange between Intelligent Electronic Devices (IEDs) and support high speed, reliable, and flexible communication in modern digital substations.

\subsection{Physical Topology}

A modern digital substation is typically organized into three hierarchical layers: the station level, bay level, and process (field) level. Communication across these layers is achieved through both horizontal communication, which occurs between devices operating at the same level, and vertical communication, which connects devices across different levels of the substation architecture. This layered structure enables coordinated monitoring, protection, control, and automation throughout the substation environment~\cite{02}.

The station level serves as the supervisory and management layer of the substation and provides the primary interface for operators and engineers. It commonly includes Human Machine Interfaces (HMIs), SCADA systems, and Remote Terminal Units (RTUs)~\cite{02}.

The bay level acts as an intermediate automation layer responsible for executing protection, control, and monitoring functions with strict real time requirements and minimal human intervention. This layer contains IEDs responsible for protection relays, metering, control operations, and time synchronization services~\cite{03}. Bay level devices communicate through both the station bus and process bus, enabling interaction between upper level supervisory systems and lower level field equipment. Through this architecture, station level applications can perform functions such as reading measurements from IEDs, issuing control commands, and coordinating protection operations across the substation~\cite{02}.

The process level represents the physical layer of the substation and includes primary electrical equipment such as circuit breaker (CB), disconnecting switch (DS), current transformer (CT), potential transformer (PT), and sensors. Both conventional and non conventional switchyard equipment may exist at this level. Since conventional equipment often relies on dedicated hard wired signaling, additional interfacing devices are required to bridge the physical and cyber domains. Devices such as Merging Unit (MU) and Intelligent Terminal (IT) are commonly employed for this purpose. MUs digitize analog current and voltage measurements and transmit them over the network, while ITs facilitate status monitoring and control signal exchange between field devices and higher substation levels.

\begin{figure}
    \centering
    \includegraphics[width=0.5\linewidth]{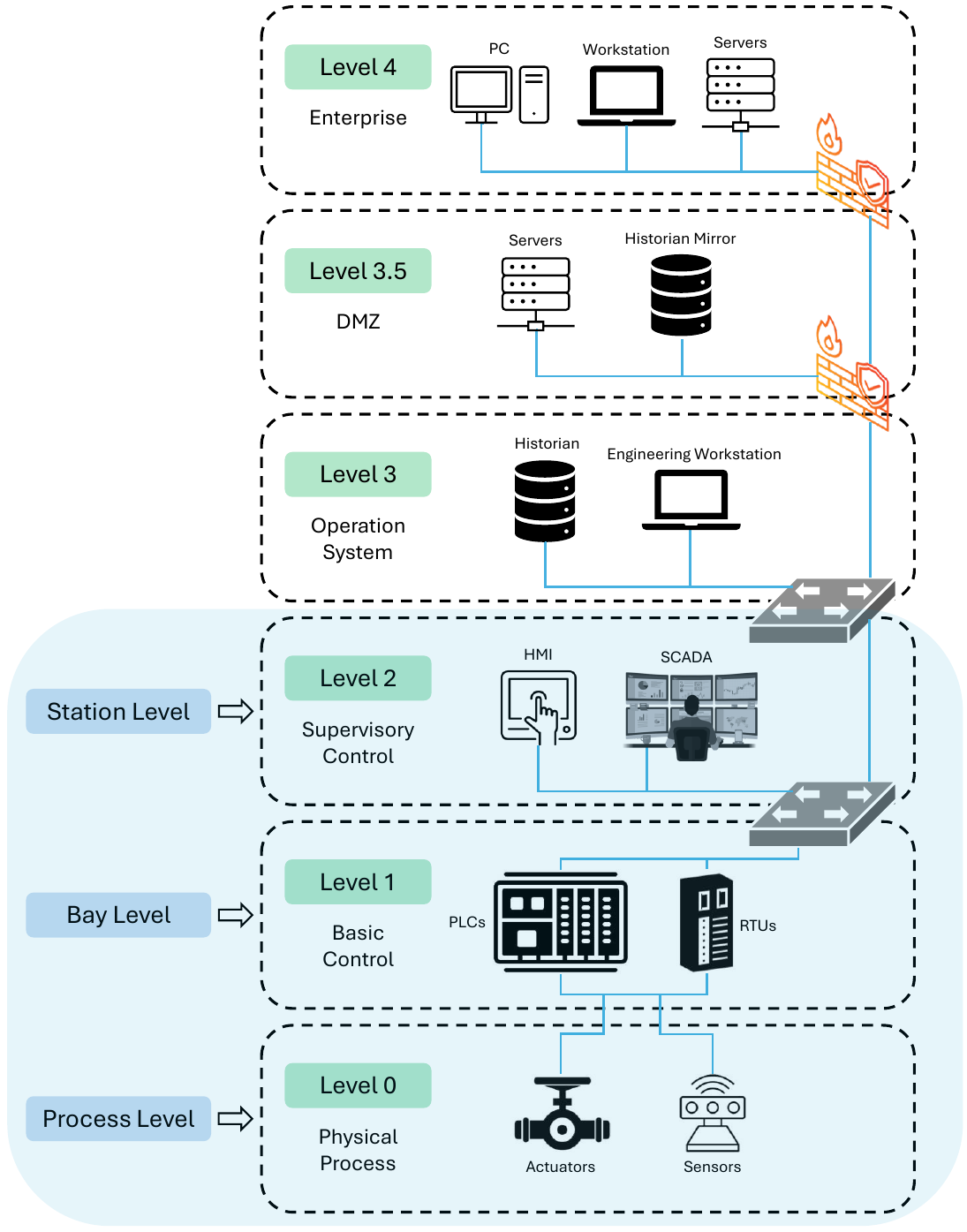}
    \caption{Mapping of digital substation architecture levels to Purdue Model Levels 0 to 2.}
    \label{fig:Purdue_Mode}
\end{figure}

These three substation layers can also be mapped to the lower levels of the Purdue Enterprise Reference Architecture, as illustrated in Figure~\ref{fig:Purdue_Mode}. In this mapping, the process level corresponds to Purdue Level 0, which includes physical processes and field devices such as sensors, actuators, CBs, and transformers. The bay level aligns with Purdue Level 1, where local control, protection, and real time automation functions are performed through IEDs and protection relays. The station level corresponds to Purdue Level 2, which contains supervisory control and monitoring systems, including SCADA servers, HMIs, and RTUs. Therefore, the architecture of a digital substation primarily spans Purdue Levels 0 through 2, representing the OT domain responsible for real time monitoring, protection, and control of critical power infrastructure.

\subsection{Network Communication Protocols}
The IEC 61850 standard introduces several communication protocols designed to support reliable and real time information exchange within digital substations. Among these, three major protocols are Generic Object Oriented Substation Events (GOOSE), which enables fast peer to peer communication between IEDs; Sampled Values (SV), which is primarily used for transmitting digitized current and voltage measurements from MUs to protection and control IEDs; and Manufacturing Message Specification (MMS), which supports client server communication for supervisory control, monitoring, configuration, and data exchange within substation automation systems.

\subsubsection{SV Protocol}

SV is a communication protocol defined within the IEC 61850 standard that enables the transmission of digitized current and voltage measurements over Ethernet networks. In digital substations, analog measurements obtained from primary electrical equipment, such as current transformers and voltage transformers, are first captured by MUs. These MUs convert the analog signals into digital data streams and transmit them as SV messages to subscribing devices, including protection, control, and monitoring IEDs. Protection IEDs, in particular, utilize these high speed measurements to detect abnormal operating conditions and execute protection schemes in real time~\cite{04}.

SV communication operates at very high transmission rates to satisfy the strict timing requirements of substation protection and monitoring applications. Typically, protection related applications use 80 samples per power cycle, while measurement and monitoring applications may use up to 256 samples per cycle~\cite{05}. The sampling rate directly affects the number of Application Service Data Units (ASDUs) contained within an SV message. For example, measurement applications generally transmit eight ASDUs per message, whereas protection applications commonly require only a single ASDU~\cite{06}.

\begin{figure*}[h]
    \centering
    \includegraphics[width=0.7\linewidth]{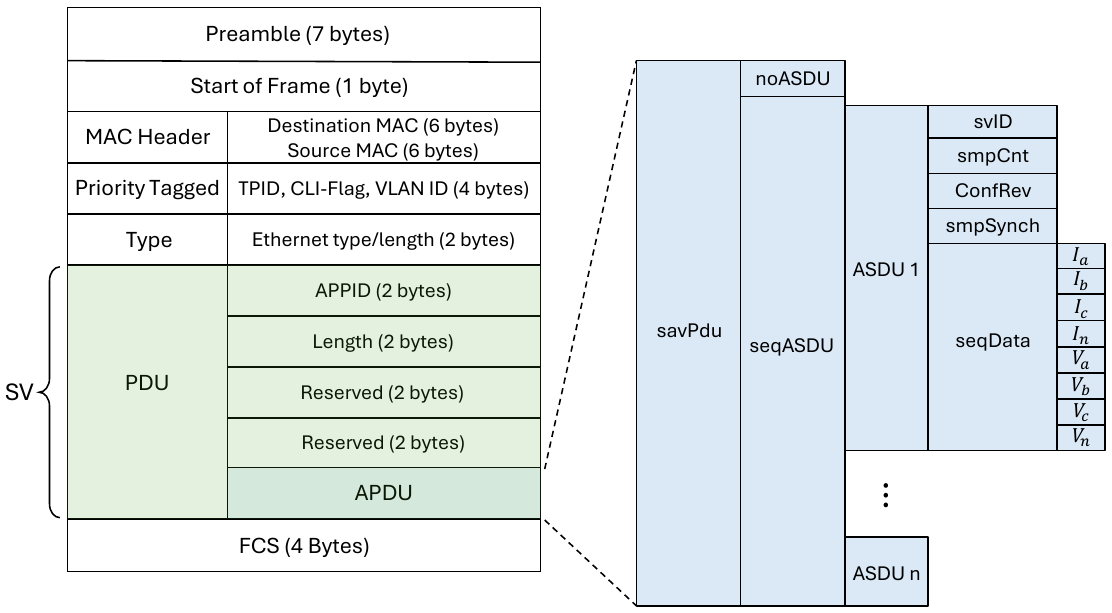}
    \caption{Ethernet Frame Format and APDU Structure of an IEC 61850 Sampled Values (SV) Message.}
    \label{fig:SV}
\end{figure*}

Figure \ref{fig:SV} illustrates both the Ethernet frame structure and the internal organization of the Application Protocol Data Unit (APDU) associated with an SV message. An SV packet may contain multiple ASDUs grouped within the sequence of ASDU field, where each ASDU follows an identical structure. The actual sampled current and voltage measurements are carried within the Sequence of Data field of each ASDU. Specifically, every ASDU includes four current values and four voltage values corresponding to the three phase electrical system and the neutral line (phases A, B, C, and Neutral). These values are illustrated as $I_{a}, I_{b}, I_{c}, I_{n}$ and $V_{a}, V_{b}, V_{c}, V_{n}$, respectively, in Figure \ref{fig:SV},

\subsubsection{GOOSE Protocol}

GOOSE was introduced within the IEC 61850 standard to support high speed and reliable exchange of operational events, status updates, alarms, and control commands between IEDs. GOOSE communication is widely used for time critical substation operations, including protection coordination, breaker status notification, switch interlocking, and fault related signaling. Operational data generated by substation equipment are organized into predefined GOOSE datasets and transmitted using a publisher subscriber communication model. In this architecture, a publisher IED multicasts GOOSE messages to one or more subscriber IEDs over Ethernet networks, allowing multiple devices to receive the same information simultaneously. Subscriber devices may listen only to specific datasets associated with their operational responsibilities, such as protection, monitoring, or control applications.

\begin{figure*}
    \centering
    \includegraphics[width=0.6\linewidth]{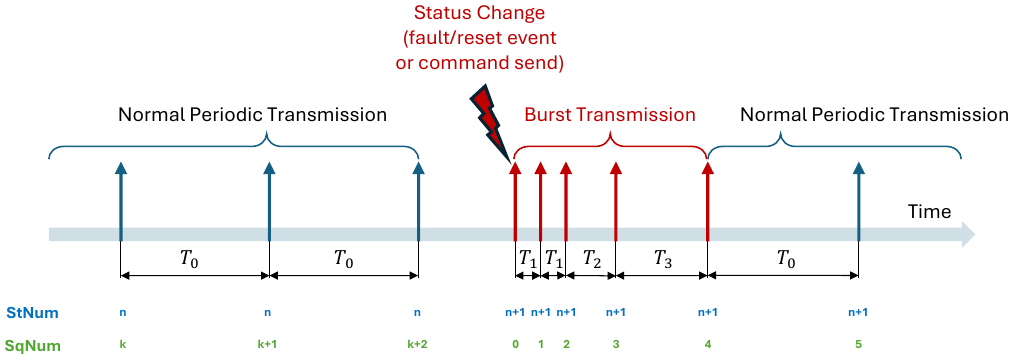}
    \caption{GOOSE transmission behavior during normal periodic and burst retransmission phases.}
    \label{fig:GOOSE_Transmission}
\end{figure*}

\begin{figure*}[h]
    \centering
    \includegraphics[width=0.7\linewidth]{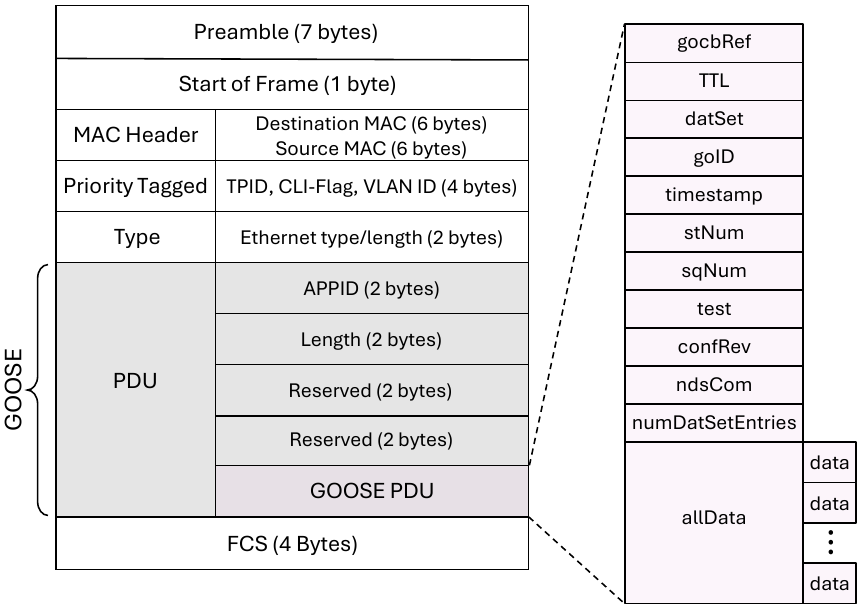}
    \caption{Encapsulation of a GOOSE Message in an Ethernet Frame.}
    \label{fig:GOOSE}
\end{figure*}

Under normal operating conditions, when no status changes occur within the GOOSE dataset, GOOSE frames are transmitted periodically using a fixed retransmission interval denoted as $T_0$. This phase is referred to as the normal periodic transmission, during which the sequence number (SqNum) is incremented for each transmission to indicate continuous message updates. However, when a state change or event occurs, the status number (StNum) is increased, the sequence number is reset, and a new GOOSE message is immediately transmitted. This event-triggered phase, referred to as the burst transmission, ensures reliable and rapid event propagation by retransmitting the updated message several times using progressively increasing time intervals, beginning with short retransmission delays ($T_1, T_2, T_3, \dots$) until eventually returning to the default interval $T_0$, as illustrated in Figure~\ref{fig:GOOSE_Transmission}. Figure~\ref{fig:GOOSE} also presents the encapsulation structure of a GOOSE message within an Ethernet frame.

\subsubsection{MMS Protocol}

MMS is a client server communication protocol defined within the IEC 61850 standard that enables information exchange between station level systems, such as SCADA servers and HMIs, and substation IEDs over Ethernet networks. According to IEC 61850-8-1, each physical device consists of a hierarchical data model including logical devices, logical nodes, data objects, and data attributes. Access to these objects is mapped to MMS services, allowing external clients to interact with IED data and control functions in a standardized manner~\cite{07}.

MMS operates over the TCP/IP protocol stack and enables reliable communication between supervisory systems and IEDs through IP based addressing. In this client server architecture, IEDs function as MMS servers, while SCADA systems or engineering workstations operate as MMS clients. The protocol supports a wide range of services for accessing and managing substation data, including reading and writing data values, reporting, event notification, file transfer, and remote device control. Common MMS services include \textit{GetNameList}, which retrieves available logical devices or data objects from an IED, \textit{GetVariableAccessAttributes}, which provides metadata and structural information about variables, and \textit{Read} and \textit{Write} services for accessing or modifying data values. Additional services such as \textit{InformationReport} support unsolicited event driven reporting, while \textit{FileOpen}, \textit{FileRead}, and \textit{FileClose} enable remote file management operations. Through these services, MMS allows clients to request CB states, retrieve measurement values, modify configuration parameters, and issue control commands to substation equipment in real time.

\section{Testbed and Data Collection} \label{sec:Testbed and Data Collection}

This section describes the design and implementation of the experimental testbed used to generate the dataset, along with the data collection methodology. The objective is to create a realistic substation environment that captures the behavior of IEC 61850 communication protocols under both normal operation and cyber-attack scenarios. The testbed integrates process-level measurements, protection and control functions, and station-level supervision, enabling the collection of synchronized network traffic and system-level data for comprehensive analysis.

\subsection{Overview of Testbed Components}
\begin{figure}
    \centering
    \includegraphics[width=0.4\linewidth]{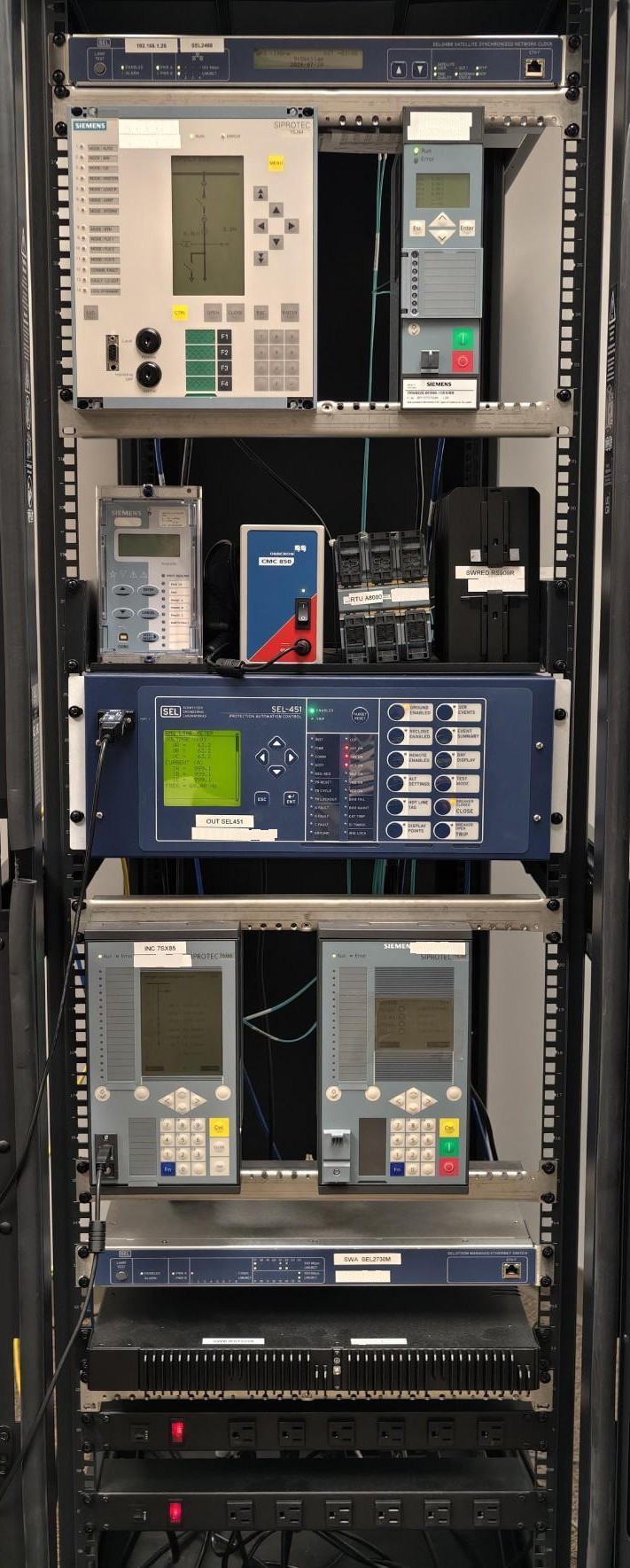}
    \caption{Canadian Institute for Cybersecurity IEC 61850 digital substation testbed.}
    \label{fig:OT_Testbed}
\end{figure}

To construct a realistic and representative dataset for IEC 61850-based substations, Canadian Institute for CyberSecurity (CIC) has established a testbed incorporating industry-grade devices across process, bay, and station levels. Figure~\ref{fig:OT_Testbed} illustrates this OT testbed, showcasing the advanced setup
designed for research and experimentation.
The key components of the testbed are briefly described below.

\subsubsection{IED}
IEDs are the core protection and control units in digital substations, responsible for monitoring electrical parameters and executing protection functions. In this testbed, four IEDs are deployed: Siemens SIPROTEC 7SX85, Schweitzer SEL-451, Siemens 7SJ64, and Siemens 7RW80. The selection of these devices intentionally spans multiple vendors to reflect the heterogeneity commonly found in real-world substations and to capture the associated interoperability and cybersecurity challenges in multi-vendor environments.

\subsubsection{RTU}
An RTU in a digital substation is responsible for collecting data from devices such as IEDs and enabling communication with supervisory control systems. It facilitates monitoring, control, and data exchange at the station level, acting as an interface between the substation and higher-level control centers. In this testbed, the RTU functionality is implemented using the A-8000 device, which aggregates data from the IEDs and supports station-level monitoring and control operations.

\subsubsection{HMI}
An HMI provides a graphical interface that allows operators to monitor system status, visualize measurements, and issue control commands within a substation. It serves as a critical component for real-time supervision and interaction with protection and control devices. In this testbed, a Siemens SIPROTEC-based HMI is employed, which is connected to the RTU and enables operator-level interaction with the substation.

\subsubsection{Merging Unit Emulator (OMICRON CMC-850)}
In digital substations, current transformer (CT) and potential transformer (PT) are used to measure current and voltage and convert them into scaled electrical signals suitable for protection and control devices. These analog signals are digitized by MUs, which publish synchronized measurements in the form of SV streams over the network. In this testbed, the functionality of MUs is emulated using the OMICRON CMC-850, which generates SV packets representing process-level measurements. It produces voltage and current data for three phases as well as neutral quantities, enabling realistic simulation of normal operating conditions and fault scenarios.

\subsubsection{Redundancy Box (RedBox)}
In IEC 61850-based substations, the Parallel Redundancy Protocol (PRP) is used to provide seamless network redundancy by transmitting duplicate frames over two independent networks, ensuring zero recovery time in case of communication failures. However, legacy or non-PRP devices cannot directly participate in such redundant networks. A Redundancy Box (RedBox) is therefore used to bridge non-PRP devices to a PRP network. In this testbed, the RSG909R RedBox is deployed to enable integration of non-PRP components, primarily supporting reliable and redundant communication for station-level devices such as the HMI.

\subsubsection{Network Infrastructure}
Two industrial switches, RST2228 and SEL-2730M, are used to interconnect devices across different levels of the architecture. These switches support VLAN and multicast traffic required for IEC 61850 communication.

\subsubsection{Time Synchronization System}
Accurate time synchronization is essential in digital substations to ensure consistent interpretation of events and measurements across distributed devices. IEC 61850 protocols such as SV and GOOSE require precise timing with sub-millisecond accuracy, which cannot be achieved using conventional methods such as Network Time Protocol (NTP). Therefore, IEEE 1588 Precision Time Protocol (PTP) is widely adopted to provide high-precision synchronization. In this testbed, a GPS antenna is connected to the SEL-2488 time synchronization device, which distributes PTP signals to all components, ensuring accurate and synchronized operation across the system.

\subsection{Testbed Architecture}

\begin{figure*}
    \centering
    \includegraphics[width=0.8\linewidth]{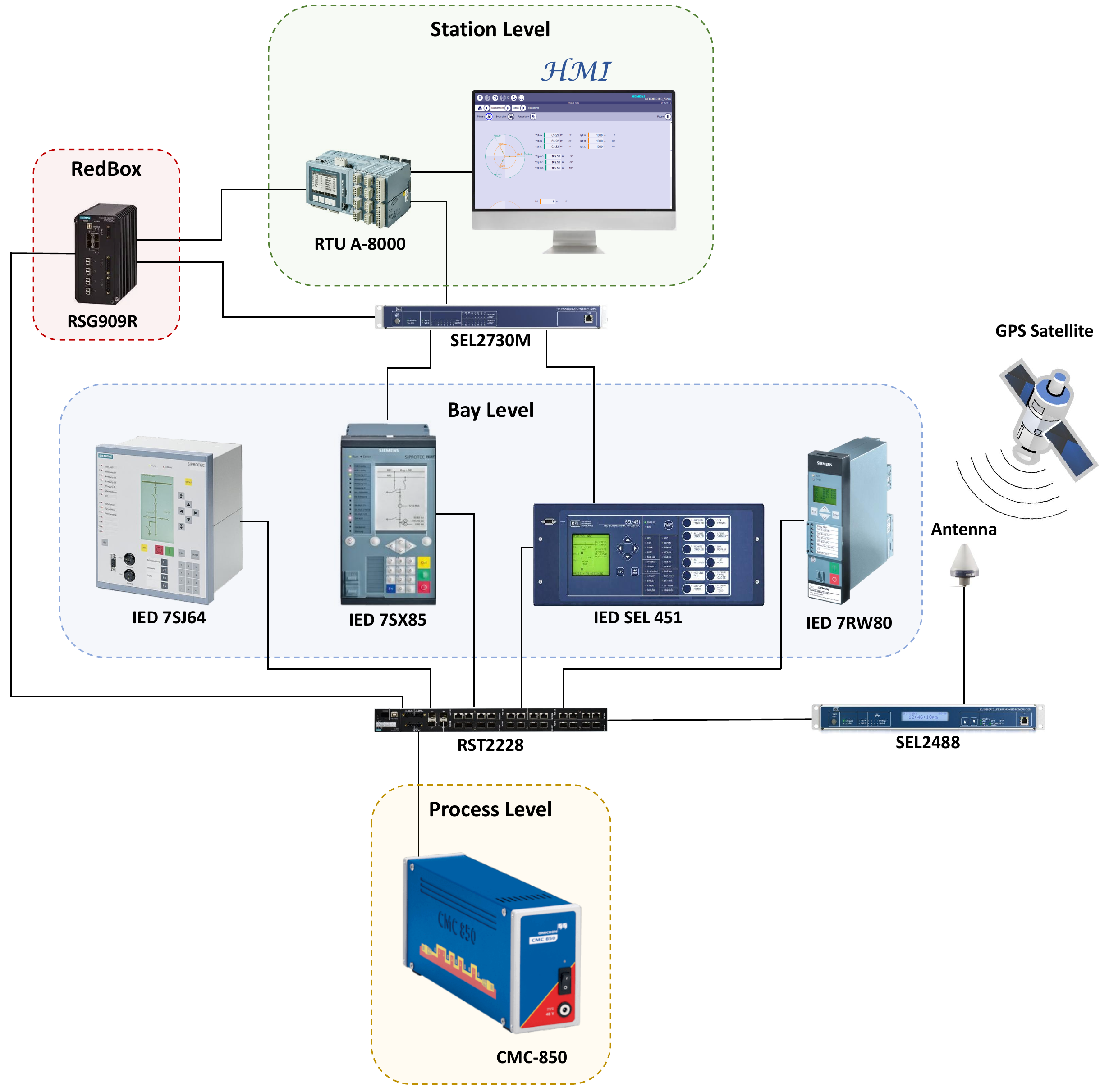}
    \caption{IEC 61850 digital substation testbed architecture across process, bay, and station levels.}
    \label{fig:testbed}
\end{figure*}

The overall architecture of the testbed follows the standard IEC 61850 hierarchical structure, consisting of process, bay, and station levels, as illustrated in Figure \ref{fig:testbed}.

At the process level, the OMICRON CMC-850 generates SV streams representing real-time voltage and current measurements. The OMICRON CMC-850 is an industry-grade testing platform widely used by protection and power system engineers for testing and validating protection devices and substation systems. Its use enables flexible emulation of various operating and fault conditions under controlled and repeatable experimental settings. Two independent SV streams are configured within the testbed. The first SV stream is transmitted from the OMICRON CMC-850 to the Siemens 7SX85 IED, while the second SV stream is transmitted from the OMICRON CMC-850 to the SEL-451 IED. These streams provide real-time measurement data to the protection devices and support the implementation and evaluation of IEC 61850 process bus communications.

\begin{figure}
    \centering
    \includegraphics[width=0.7\linewidth]{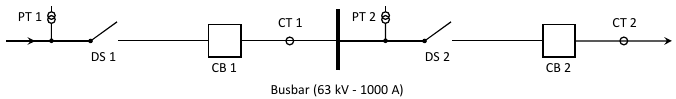}
    \caption{Single-line diagram of the protected feeder.}
    \label{fig:Feeder}
\end{figure}

At the bay level, the primary protection scheme consists of a feeder with a single incoming and a single outgoing line, as illustrated in Figure \ref{fig:Feeder}. The incoming feeder is protected by the IED 7SX85, while the outgoing feeder is protected by the IED SEL-451. Each feeder includes a CB and a DS. These IEDs implement critical protection functions, identified according to ANSI/IEEE device function numbers, including instantaneous/time overcurrent protection (50/51), instantaneous/time ground overcurrent protection (50N/51N), undervoltage protection (27), and overvoltage protection (59).

In addition, the IED 7SJ64 and IED 7RW80 are included in the testbed for two primary purposes. First, these devices represent legacy equipment, enabling the evaluation of potential cybersecurity issues associated with older IEDs within modern IEC 61850-based environments. Second, their inclusion allows the implementation of reverse interlocking via GOOSE communication involving more than two IEDs, thereby facilitating the study of multi-device coordination scenarios. It is important to note that these two IEDs are not assigned to protect any primary components within the testbed and do not receive SV streams; instead, they participate solely in GOOSE-based communication and interlocking functions. Overall, the testbed contains seven active GOOSE streams. Three GOOSE streams are published by the Siemens 7SX85, two GOOSE streams are published by the SEL-451, one GOOSE stream is published by the Siemens 7SJ64, and one GOOSE stream is published by the Siemens 7RW80.

MMS communication is established between the RTU and the Siemens 7SX85 and SEL-451 IEDs, enabling supervisory monitoring, status acquisition, event retrieval, and remote control functions. The RedBox ensures reliable communication by enabling PRP-based redundancy for station-level devices.

\subsection{Operational Scenarios}

The developed testbed supports multiple operational scenarios representing realistic substation behavior under both normal and fault conditions. The considered operational scenarios are described as follows:

\begin{itemize}[leftmargin=*]

\item \textbf{Normal Operation:}  
The system operates under steady-state conditions with nominal voltage and current levels. Three-phase signals remain balanced with expected sinusoidal behavior and consistent phase shifts. During this scenario, standard substation activities are performed, including routine CB opening and closing operations. These switching events generate corresponding GOOSE messages and MMS updates, reflecting normal control workflows.

\item \textbf{Overcurrent Fault (50/51):}  
An overcurrent condition is introduced to emulate excessive current flow in the feeder. This results in a significant increase in current magnitude within SV streams. Protection IEDs detect the abnormal current and issue trip commands, leading to CB operation. The event is reflected in rapid GOOSE message updates (e.g., changes in stNum and sqNum), along with corresponding MMS logs capturing protection actions and system status transitions.

\item \textbf{Ground Fault (50N/51N):}  
A single-line-to-ground fault is simulated to represent an insulation failure or unintended connection to ground. This scenario introduces imbalance in phase currents and voltages, with a noticeable increase in zero-sequence components ($I_n$ and $V_n$). Protection mechanisms respond by identifying the faulted phase and initiating isolation procedures.

\item \textbf{Undervoltage Condition (27):}  
A reduction in voltage magnitude is applied to emulate conditions such as load stress or upstream supply issues. In this case, SV streams reflect decreased voltage levels across all phases, while current behavior depends on load characteristics. Protection devices monitor voltage thresholds and may trigger alarms or control actions if predefined limits are violated.

\item \textbf{Overvoltage Condition (59):}  
An overvoltage scenario is introduced to represent abnormal increases in system voltage, which may occur due to switching events or system instability. SV measurements capture elevated voltage amplitudes, potentially affecting insulation and equipment safety. Protection IEDs detect the condition and may initiate mitigation actions depending on configured thresholds. 

\end{itemize}

In addition, reverse interlocking mechanisms implemented via GOOSE communication between IEDs are actively observed, enabling the capture of coordinated protection and control logic across multiple devices.

\subsection{Attack Scenarios}

This dataset focuses exclusively on SV attack scenarios and these attack scenarios are designed in alignment with the MITRE ATT\&CK framework for ICS. All attacks originate from a compromised HMI, representing a practical and commonly targeted entry point in operational environments. The compromise is assumed to occur via an initial access vector, after which an adversarial agent deployed on the HMI establishes communication with a command-and-control (C2) infrastructure based on MITRE CALDERA. It is important to note that several attack scenarios rely on a prior reconnaissance phase, during which the attacker performs network sniffing to extract protocol-specific parameters required for crafting valid malicious packets. The detailed mapping of all attack steps to MITRE ATT\&CK ICS tactics and techniques is provided in Table~\ref{tab:mitre_mapping}.

\begin{table*}[h]
\centering
\caption{Attack-chain mapping of implemented scenarios to MITRE ATT\&CK for ICS tactics and techniques}
\label{tab:mitre_mapping}

\resizebox{\textwidth}{!}{
\begin{tabular}{llll}
\hline
Attack Scenario & Attack Phase (Tactic) & Technique (ID) & Description \\
\hline

\multirow{4}{*}{SV Traffic Reconnaissance}
& Initial Access & Replication Through Removable Media (T0847) & Compromise of HMI via malicious USB device\\
& C2 & Standard Application Layer Protocol (T0869) & Remote control via CALDERA \\
& Discovery & Network Sniffing (T0842) & Capture SV streams and extract parameters \\
& Impact & None & Information gathering for subsequent attacks \\

\hline
\multirow{4}{*}{High-Rate SV Flooding (DoS)}
& Initial Access & Replication Through Removable Media (T0847) & Compromise of HMI \\
& C2 & Standard Application Layer Protocol (T0869) & Remote execution via CALDERA \\
& Execution & Command-Line Interface (T0807) & High-frequency SV transmission \\
& Impact & Loss of Control (T0827) & Degradation of real-time processing \\

\hline
\multirow{4}{*}{FDI-Voltage-Current}
& Initial Access & Replication Through Removable Media (T0847) & Compromise of HMI \\
& C2 & Standard Application Layer Protocol (T0869) & Remote control via CALDERA \\
& Execution & Command-Line Interface (T0807) & Injection of falsified voltage and current measurements \\
& Impact & Manipulation of Control (T0831) & Misleading protection decisions \\

\hline
\multirow{4}{*}{FDI-smpSynch}
& Initial Access & Replication Through Removable Media (T0847) & Compromise of HMI \\
& C2 & Standard Application Layer Protocol (T0869) & Remote execution via CALDERA \\
& Execution & Command-Line Interface (T0807) & Injection of falsified synchronization status (smpSynch) \\
& Impact & Manipulation of Control (T0831) & Disruption of measurement synchronization consistency \\

\hline
\multirow{4}{*}{Replay Attack}
& Initial Access & Replication Through Removable Media (T0847) & Compromise of HMI \\
& C2 & Standard Application Layer Protocol (T0869) & Remote control via CALDERA agent \\
& Discovery & Network Sniffing (T0842) & Capture of legitimate SV traffic \\
& Execution & Command-Line Interface (T0807) & Reuse of captured SV messages \\
& Impact & Manipulation of Control (T0831) & Trigger unintended operations \\

\hline
\end{tabular}
}
\end{table*}

\begin{itemize}[leftmargin=*]

\item \textbf{SV Traffic Reconnaissance:}  
The attacker captures legitimate SV traffic using network sniffing techniques to extract critical parameters such as APPID, smpCnt patterns, and dataset structure. This step is essential for enabling subsequent SV-based attacks by ensuring that injected packets conform to expected protocol characteristics.

\item \textbf{High-Rate SV Flooding (DoS):}  
This attack represents a DoS scenario in which the attacker generates SV packets at an abnormally high rate, exceeding the nominal sampling frequency. The excessive traffic can overwhelm network and processing resources at subscriber devices, resulting in processing overload, delayed or missed measurements, and degradation of real-time system performance. In severe cases, the attack may impair the ability of protection and monitoring functions to operate reliably.

To evaluate the impact of this attack, forged SV packets were injected at a rate of 8,000 packets per second for each SV stream, significantly exceeding the nominal transmission rate of 4,800 packets per second described later. The increased traffic overloads the subscriber IEDs with excessive SV messages, preventing them from processing the legitimate measurements in a timely manner. As illustrated in Figures~\ref{fig:sel_comparison} and \ref{fig:siemens_comparison}, both the SEL and Siemens IEDs are adversely affected by the attack. Under normal operation, the measured voltage and current waveforms accurately follow the physical system. However, during the DoS attack, both devices fail to track the actual voltage and current values, demonstrating that excessive SV traffic can disrupt the timely delivery and processing of legitimate measurements, thereby compromising the reliability of protection and monitoring functions.

\begin{figure}
    \centering

    \begin{subfigure}[b]{0.95\linewidth}
        \centering
        \includegraphics[width=0.51\linewidth]{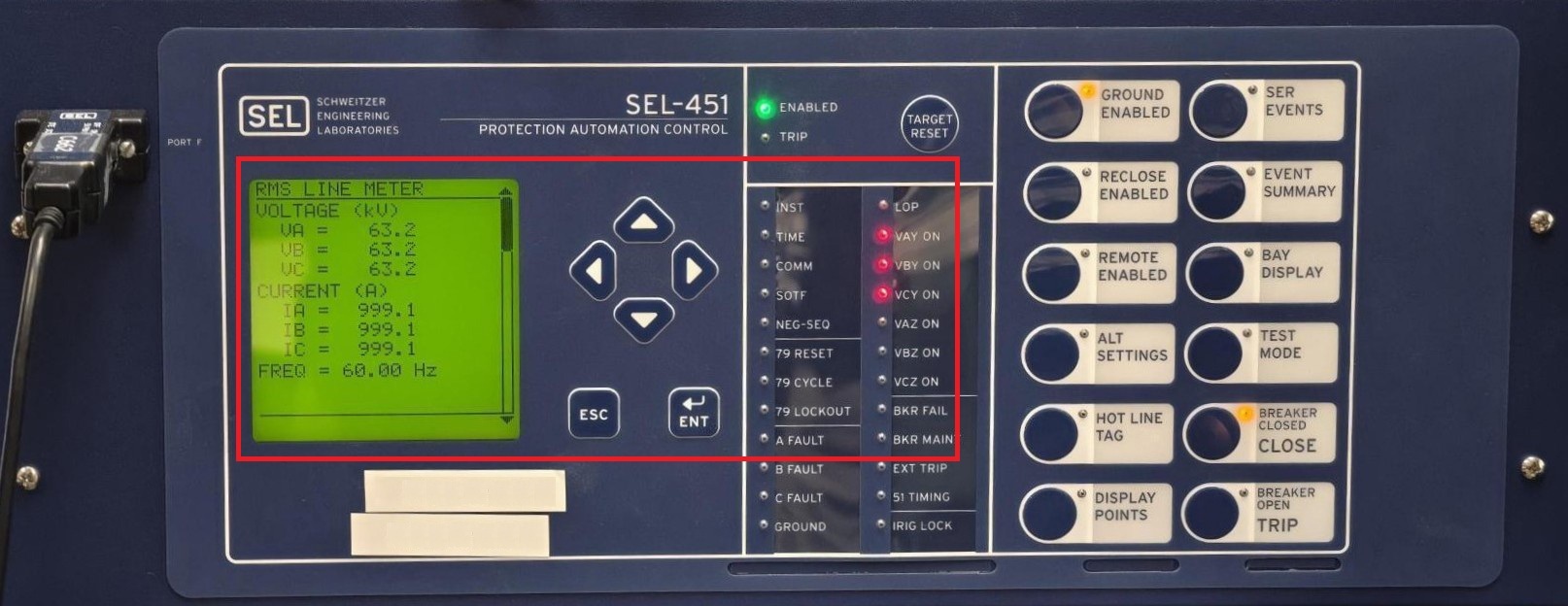}
        \caption{Normal operation}
        \label{fig:sel_benign}
    \end{subfigure}

    \vspace{0.5cm}

    \begin{subfigure}[b]{0.95\linewidth}
        \centering
        \includegraphics[width=0.5\linewidth]{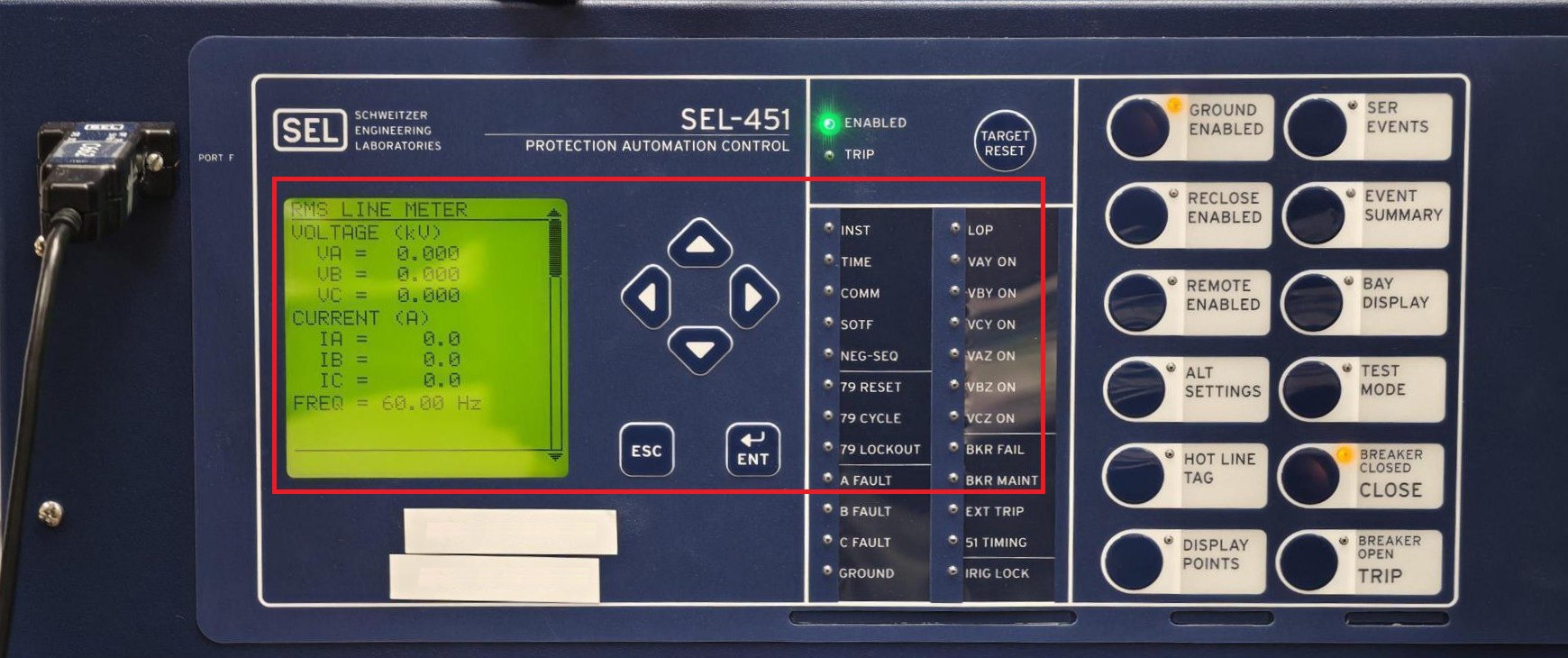}
        \caption{DoS attack}
        \label{fig:sel_attack}
    \end{subfigure}

    \caption{SEL IED measurements during normal operation and under DoS attack.}
    \label{fig:sel_comparison}
\end{figure}

\begin{figure}
    \centering

    \begin{subfigure}[b]{0.25\linewidth}
        \centering
        \includegraphics[width=\linewidth]{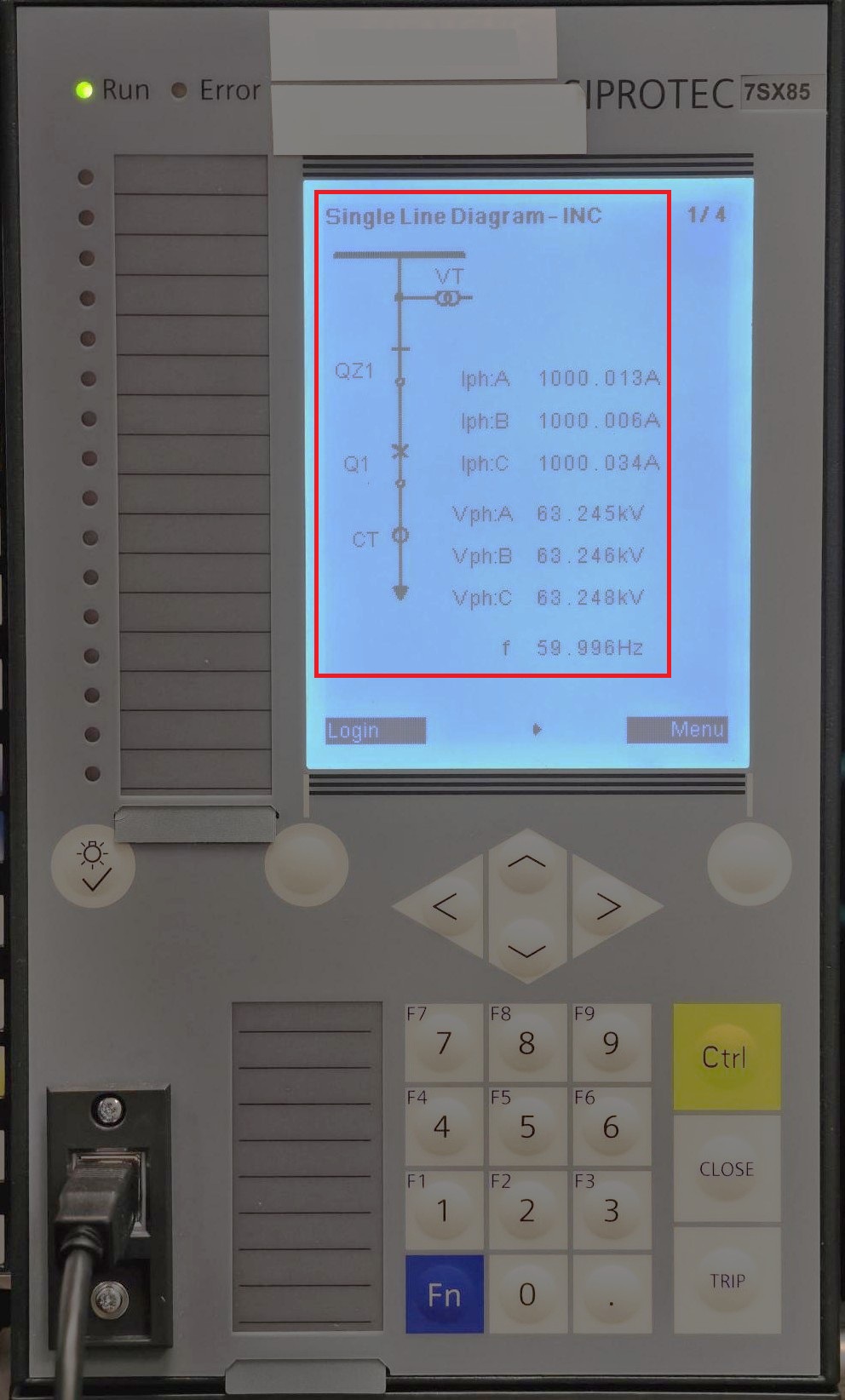}
        \caption{Normal operation}
        \label{fig:siemens_benign}
    \end{subfigure}%
    \hspace{0.2\linewidth}%
    \begin{subfigure}[b]{0.25\linewidth}
        \centering
        \includegraphics[width=\linewidth]{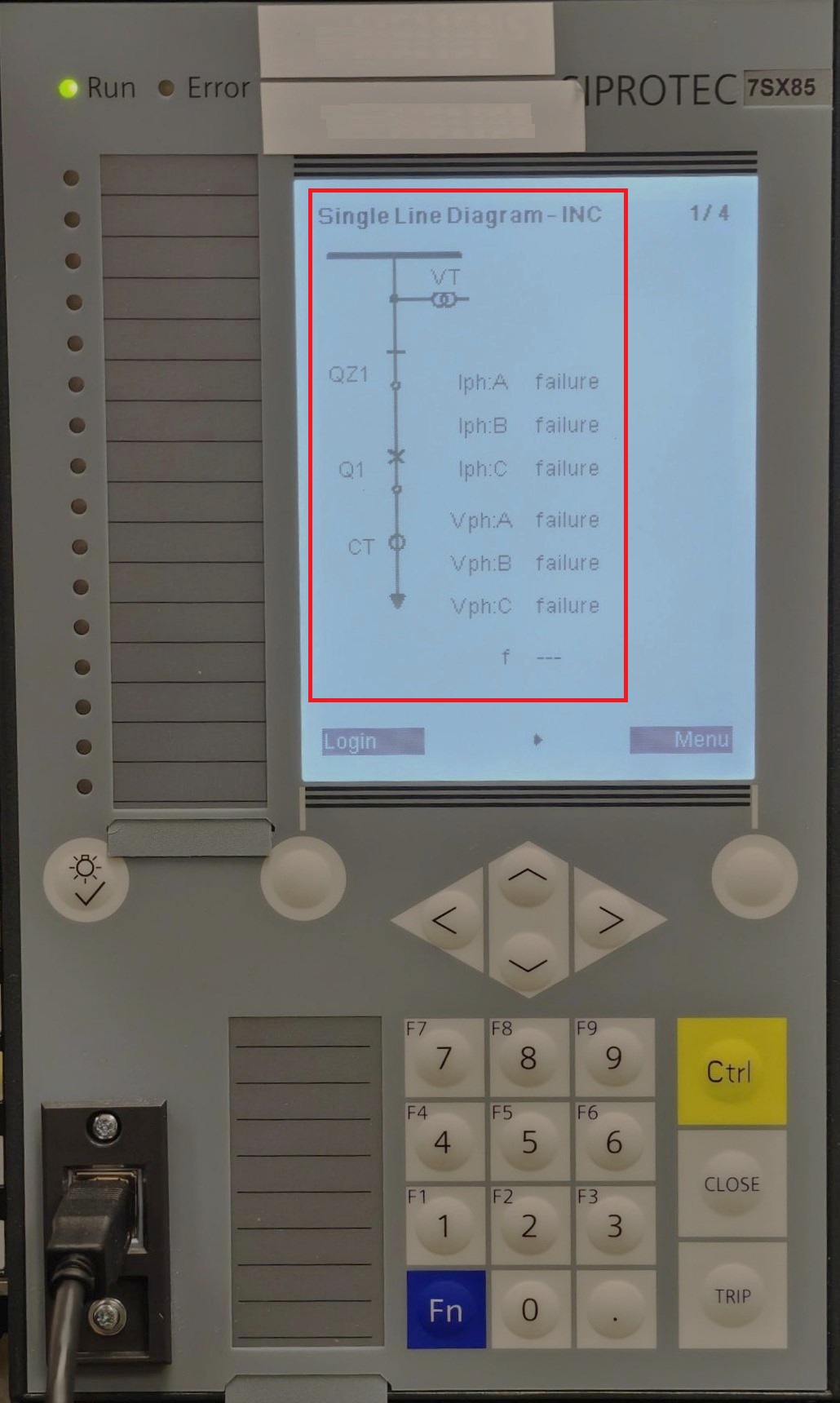}
        \caption{DoS attack}
        \label{fig:siemens_attack}
    \end{subfigure}

    \caption{Siemens IED measurements during normal operation 
    and under DoS attack.}
    \label{fig:siemens_comparison}
\end{figure}

\item \textbf{FDI-Voltage-Current:}  
This FDI attack generates a forged SV stream and injects it into the network while modifying voltage and current measurement values. Using protocol parameters obtained during the reconnaissance phase, the attacker crafts SV packets that conform to the expected communication characteristics but contain falsified measurement data. As a result, subscriber IEDs may interpret the injected measurements as legitimate, potentially leading to incorrect monitoring, protection, and control decisions.

\item \textbf{FDI-smpSynch:}  
This FDI attack targets the integrity of SV streams by manipulating the synchronization field (smpSynch). By injecting SV packets containing falsified synchronization status information, the attacker can affect the perceived timing accuracy and synchronization consistency of measurements, potentially degrading the reliability of protection, monitoring, and control functions.

\item \textbf{SV Replay Attack:}  
Previously captured SV messages are retransmitted to the network without modification. Due to the continuous periodic transmission of SV, replayed packets may be accepted as legitimate measurements unless mechanisms are in place to verify the freshness of received messages, such as sequence progression, timing consistency, or cryptographic replay protection.

\end{itemize}

In the FDI-Voltage-Current, FDI-smpSynch, and Replay attack scenarios, the released dataset was generated by injecting malicious SV packets while the legitimate SV stream remained active. As an additional validation experiment, these attacks were also evaluated in the absence of legitimate SV traffic, allowing only the forged SV stream to be received by the subscriber devices. The experimental results revealed different behaviors for the two commercial IEDs. The SEL-451 successfully accepted the forged SV packets, and the injected voltage and current measurements were correctly displayed on both the relay front panel and the HMI, indicating that the relay processed the malicious stream as a valid measurement source. In contrast, the Siemens 7SX85 did not accept the forged stream and instead reported a synchronization failure, resulting in invalid voltage and current measurements. This observation suggests that the Siemens relay is more sensitive to the timing characteristics and sampling rate of incoming SV packets. A possible explanation is that the standard network interface card (NIC) used on the packet injection host cannot maintain the strict timing accuracy required to generate SV packets at the nominal rate of 4,800 packets per second with sufficiently low jitter. Consequently, minor timing deviations that are tolerated by the SEL relay may exceed the synchronization requirements enforced by the Siemens implementation.

\subsection{Data Collection}

The dataset is generated as a comprehensive combination of normal operation, electrical fault conditions, and cyber-attack scenarios, enabling the analysis of system behavior under normal, fault, and adversarial settings.

Network traffic was captured using a port mirroring (SPAN) configuration on the RSG909R RedBox, where one physical port was designated as the monitoring interface. This setup enables the duplication of all incoming and outgoing traffic across the network and forwards it to the capture port. As a result, all IEC 61850 protocol traffic, including SV, GOOSE messages, and MMS communications, is collected in a centralized and synchronized manner. 
In addition to raw packet captures, protocol-specific features were extracted to provide a structured representation of the network traffic suitable for analysis and ML applications.

To protect sensitive network and device information while preserving the analytical utility of the dataset, an anonymization procedure was applied following the methodology described in~\cite{anonymization}. Sensitive identifiers, including IP addresses, MAC addresses, and selected protocol-specific fields, were anonymized before the dataset was released.

\begin{figure*}[t]
\centering

\begin{subfigure}[t]{0.49\linewidth}
    \centering
    \includegraphics[width=\linewidth]{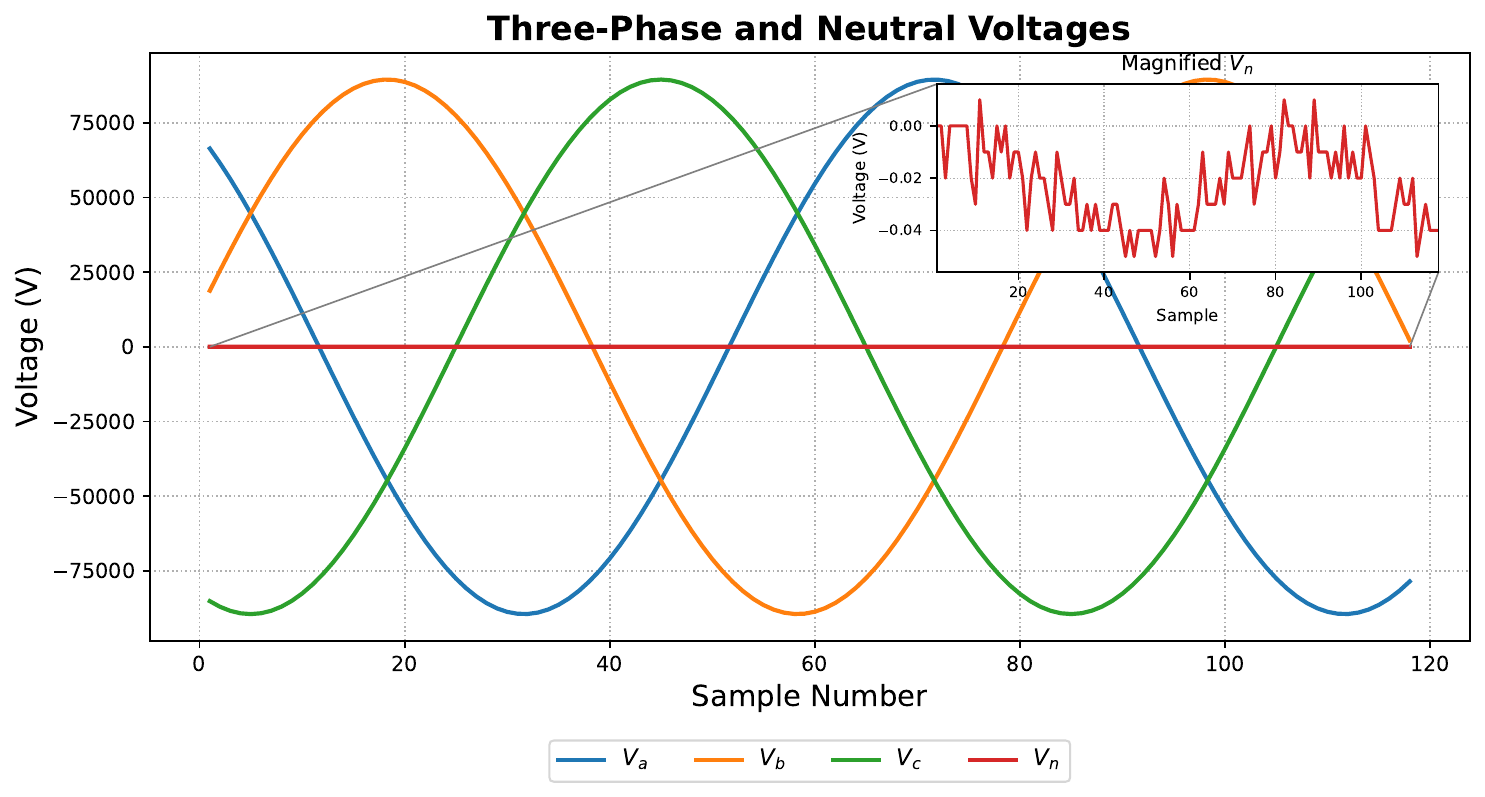}
    \caption{Three-phase and neutral voltages.}
\end{subfigure}
\hfill
\begin{subfigure}[t]{0.49\linewidth}
    \centering
    \includegraphics[width=\linewidth]{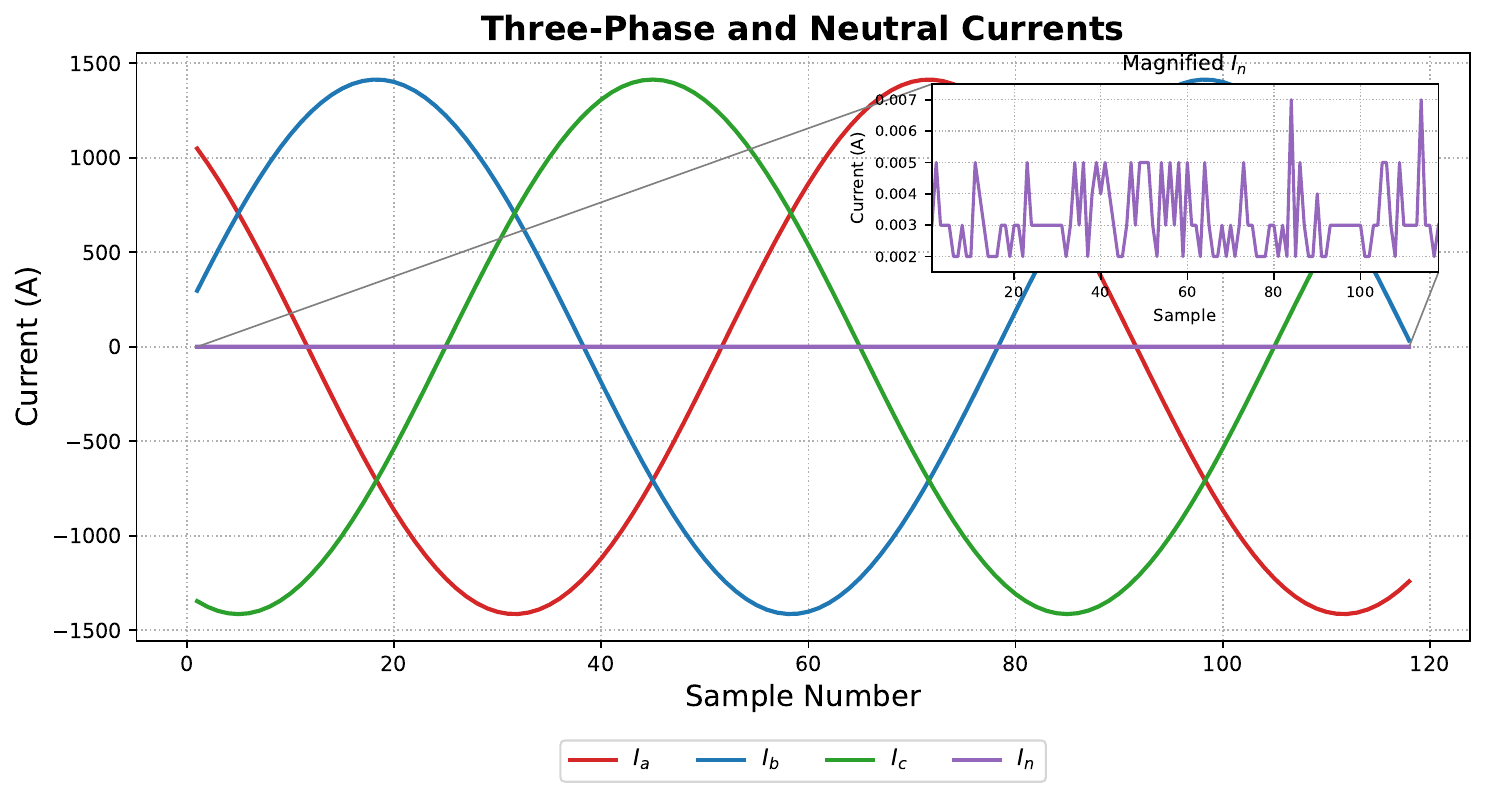}
    \caption{Three-phase and neutral currents.}
\end{subfigure}

\caption{SV measurements of the incoming feeder in normal operation mode.}
\label{fig:sv_waveforms}
\end{figure*}

For SV traffic, a set of 17 features was derived, capturing both communication-level attributes and process-level measurements. These features are summarized in Table~\ref{tab:sv_features}. It is important to note that the dataset includes two distinct SV streams, corresponding to the two primary protection IEDs in the testbed. Specifically, one SV stream is generated for the IED 7SX85 and another for the IED SEL-451, reflecting measurements from their respective feeder segments.
The nominal operating conditions correspond to RMS values of $V_{ph} = 63\,\mathrm{kV}$ and $I_{ph} = 1000\,\mathrm{A}$. However, the values transmitted in SV packets represent instantaneous samples of the underlying sinusoidal waveforms. For example, the voltage signals can be expressed as $v(t) = \sqrt{2}\,V_{ph}\sin(\omega t)$, and similarly for current as $i(t) = \sqrt{2}\,I_{ph}\sin(\omega t)$. 
Furthermore, the encoded values are scaled such that voltage is represented in decivolts and current in milliamperes. The system operates at a frequency of $60\,\mathrm{Hz}$, and SV packets are transmitted at a rate of 80 samples per cycle, resulting in a total of 4800 packets per second for each stream. The three-phase voltage and current signals follow sinusoidal waveforms with $120^\circ$ phase shifts, which can be expressed as:
\begin{equation}
\begin{aligned}
V_a(t) &= \sqrt{2}\,V_{ph}\sin(\omega t), \\
V_b(t) &= \sqrt{2}\,V_{ph}\sin(\omega t - 120^\circ), \\
V_c(t) &= \sqrt{2}\,V_{ph}\sin(\omega t + 120^\circ),
\end{aligned}
\end{equation}
and similarly for the current signals.
Figure~\ref{fig:sv_waveforms} illustrates the three-phase voltage and current waveforms, along with the corresponding neutral components ($V_n$ and $I_n$), for one SV stream associated with the incoming feeder in normal operation mode.

\begin{table*}
\centering
\caption{Features Extracted from IEC 61850 SV Traffic.}
\label{tab:sv_features}
\resizebox{\textwidth}{!}{
\begin{tabular}{ll}
\hline
Category & Features \\
\hline
Communication & Timestamp, Src MAC (hashed), Dst MAC (hashed), EtherType, APPID \\
SV Control & svID, smpCnt, confRev, smpSynch \\
Measurements & $I_a, I_b, I_c, I_n, V_a, V_b, V_c, V_n$ \\
\hline
\end{tabular}
}
\end{table*}

For GOOSE traffic, a set of 17 features was extracted to capture both communication behavior and protocol-specific semantics. These features are summarized in Table~\ref{tab:goose_features}.
Two distinct temporal attributes are included to support precise analysis. The first is the timestamp obtained from the packet capture interface (e.g., Wireshark), which reflects the arrival time of each packet at the monitoring point. The second is the PDU timestamp embedded within the GOOSE message itself, representing the time of the last status change event associated with a given GOOSE stream.
The inter-arrival time feature captures the time difference between consecutive GOOSE packets within the same stream.  
This feature enables the identification of event-driven bursts and provides valuable insight into both normal protection operations and potential anomalous or malicious activities.
To uniquely identify individual GOOSE communication flows, a stream identifier is derived as a hash of the source MAC address, destination MAC address, APPID, and gocbRef. This stream ID allows consistent tracking of each GOOSE publisher-subscriber relationship across the dataset.
\begin{table*}[h]
\centering
\caption{Extracted features for GOOSE traffic.}
\label{tab:goose_features}
\resizebox{\textwidth}{!}{
\begin{tabular}{ll}
\hline
Category & Features \\
\hline
Communication & Timestamp (sniffer), Src MAC (hashed), Dst MAC (hashed), VLAN ID, APPID \\
GOOSE Control & gocbRef (hashed), Dataset (hashed), stNum, sqNum, confRev, test, ndsCom, PDU Timestamp \\
Derived & Stream ID, Inter-arrival Time, Payload (hashed), Payload Changed \\
\hline
\end{tabular}
}
\end{table*}

For MMS communication, network flow-based feature extraction was performed using CICFlowMeter~\cite{16}. Unlike SV and GOOSE protocols, which require protocol-specific parsing, MMS traffic was analyzed at the flow level by aggregating packets belonging to the same bidirectional communication session. The extracted dataset contains 83 flow-based features encompassing communication statistics, temporal behavior, packet length characteristics, header information, flag counts, throughput metrics, inter-arrival times, active and idle flow durations, and forward/backward traffic properties. Examples of these features include flow duration, packet rates, byte rates, packet length statistics, TCP flag counters, inter-arrival time measurements, window sizes, and subflow statistics. These flow-level representations provide a comprehensive characterization of MMS communication behavior and are particularly suitable for cybersecurity analysis, anomaly detection, intrusion detection, and ML-based security applications within IEC 61850-enabled digital substations.

It is important to note that although the attack scenarios implemented in this dataset focus on the SV protocol, network traffic from all IEC 61850 communication protocols present in the testbed was captured simultaneously. Consequently, each experiment includes synchronized packet captures and corresponding feature datasets for SV, GOOSE, and MMS communications. However, only the SV dataset was manually labeled according to the operational conditions and attack scenarios. The GOOSE and MMS datasets are provided as unlabeled traffic traces, enabling future research on cross-protocol analysis, anomaly detection, attack propagation studies, and multi-protocol cybersecurity monitoring within IEC 61850-based digital substations.

\subsubsection{Dataset Labeling and Class Statistics}

Each record in the dataset is labelled according to the operational condition or attack scenario represented by the corresponding SV traffic. Unlike many existing IEC~61850 datasets that provide labels at the scenario or capture level, the proposed dataset adopts a fine-grained packet-by-packet labeling strategy. Each individual SV packet is independently annotated based on its actual operational context, allowing precise identification of normal behavior, legitimate power system events, and malicious activities. This fine-grained labeling significantly improves the dataset's suitability for training and evaluating machine learning and deep learning models that operate at the packet level, while also supporting detailed analysis of attack progression over time.

Normal operating conditions are labeled as benign, while traffic generated during power system faults is labeled as event. Attack samples are categorized according to the implemented attack scenarios, including DoS, FDI targeting the smpSynch field, FDI targeting voltage and current measurements, and Replay attacks.

\begin{figure}
    \centering
    \includegraphics[width=\linewidth]{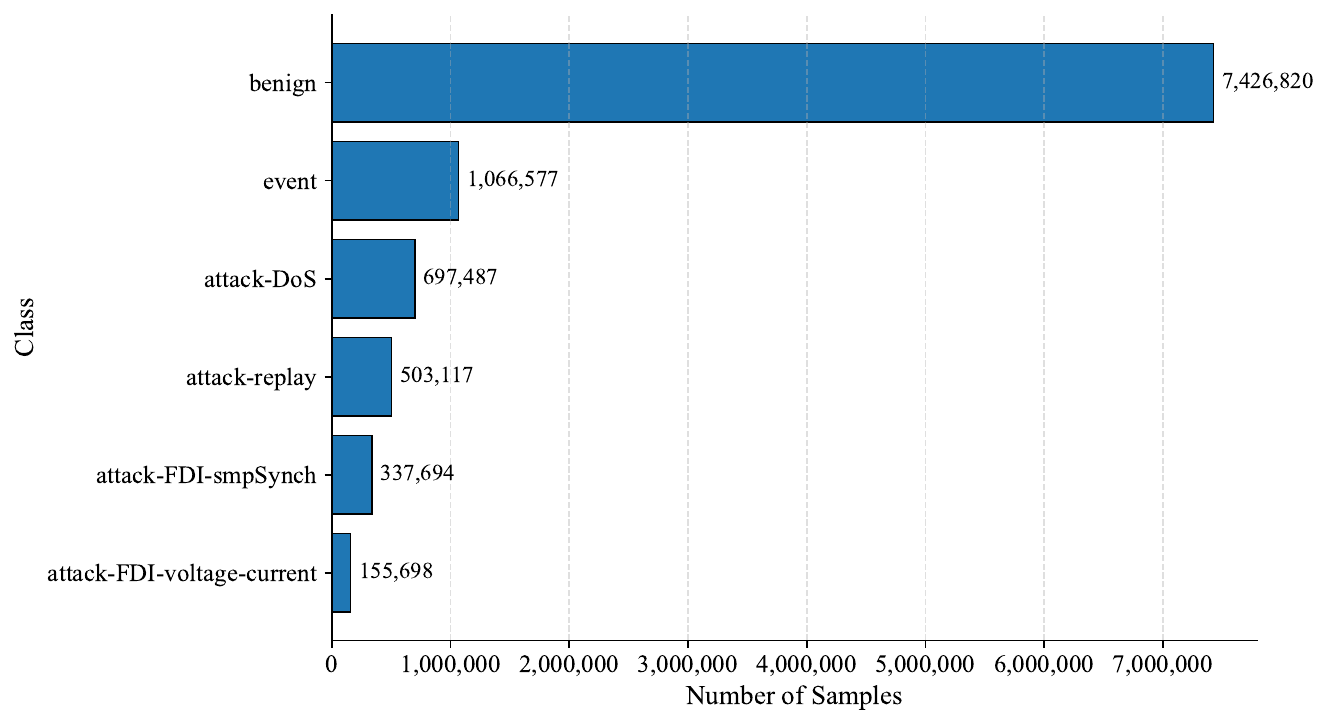}
    \caption{Distribution of samples across the six classes in the proposed dataset.}
    \label{fig:class_distribution}
\end{figure}

Figure~\ref{fig:class_distribution} summarizes the class distribution of the SV dataset. The dataset supports binary classification by grouping the benign and event classes as legitimate traffic and treating all attack categories as malicious traffic. At the same time, the original packet-level labels enable multi-class classification, allowing models to distinguish between different cyberattack types while preserving normal operational events as separate classes.

\section{Experiments and Evaluations}\label{sec:Experiments and Evaluations}

This section presents the experimental evaluation of the proposed dataset using a range of ML and DL techniques. The primary objective is to assess the suitability of the dataset for anomaly detection and cyberattack classification tasks in IEC 61850-based digital substations. By employing diverse analytical approaches, we demonstrate the capability of the dataset to support multiple detection paradigms and provide a reliable benchmark for the development and evaluation of data-driven cybersecurity solutions in OT environments.

The experiments involving both ML and DL models were conducted on a Dell Latitude 5410 workstation running Microsoft Windows 11 Enterprise. The system was equipped with an Intel x64-based processor operating at approximately 1.8 GHz and 16 GB of RAM. This computing environment provided sufficient resources for data preprocessing, model training, and performance evaluation across all experimental scenarios.

To assess the effectiveness of the proposed dataset across classification task, several representative ML and DL algorithms were evaluated. These models were selected because of their widespread adoption and demonstrated performance in cybersecurity and anomaly detection applications. The evaluated ML methods include Naive Bayes (NB), Decision Tree (DT), and Extreme Gradient Boosting (XGBoost), while the DL approaches comprise Multilayer Perceptron (MLP) and Long Short-Term Memory (LSTM) networks. Together, these models represent diverse learning paradigms and provide a comprehensive assessment of the dataset's suitability for data-driven security analytics.

To assess the effectiveness of the proposed dataset, a set of widely adopted classification metrics was employed. These metrics provide a comprehensive evaluation of model performance and are commonly used in anomaly detection and cybersecurity research. Specifically, accuracy, precision, recall, and F1-score were used to quantify the detection and classification capabilities of both ML and DL approaches.

The dataset was divided into training and testing subsets using a stratified holdout strategy. Specifically, 70\% of the samples were allocated to the training set and 30\% to the testing set. To prevent data leakage, the test set was completely isolated during preprocessing and model training. All preprocessing operations, including feature scaling, and categorical encoding, were fitted exclusively on the training data and subsequently applied to the testing data. Numerical features were processed using median imputation followed by standardization to zero mean and unit variance. Categorical features were imputed using one-hot encoding.

The timestamp feature was excluded from the model inputs to prevent the classifiers from exploiting temporal information that could be specific to the data collection process or attack execution intervals. Retaining such information could allow the models to distinguish classes based on when the samples were captured rather than on the underlying network and protocol characteristics, potentially leading to overly optimistic performance estimates. Excluding the timestamp therefore provides a fairer and more meaningful evaluation of the models' ability to identify different traffic classes based on their intrinsic features. Apart from the timestamp, all available features were retained, including features exhibiting some degree of correlation. No correlation-based feature elimination was performed, as the objective was to evaluate the models using the complete set of available protocol and traffic characteristics rather than imposing an additional feature-selection step.

\subsection{Model Configuration}

Five representative ML and DL models were evaluated.
The DT classifier was configured with a maximum tree depth of 10. The NB model employed the Gaussian Naive Bayes implementation with default parameters.
The XGBoost classifier was configured with 100 boosting trees, a maximum depth of 10, a learning rate of 0.01, and the multi objective function. Multi-class logarithmic loss was used as the optimization metric.

The MLP consisted of two hidden layers containing 256 and 128 neurons, respectively. ReLU activation functions and the Adam optimizer were employed with a learning rate of 0.001 and a batch size of 256. Training was limited to 100 iterations. Early stopping was enabled using a validation fraction of 15\%, and training terminated when no improvement was observed for five consecutive iterations.

The LSTM model consisted of a single LSTM layer with 128 hidden units, followed by a dropout layer with a rate of 0.3, a fully connected layer with 64 ReLU neurons, and a second dropout layer with a rate of 0.2. The output layer contained six neurons with a softmax activation function corresponding to the six dataset classes. The network was trained using the Adam optimizer with a learning rate of 0.001, sparse categorical cross-entropy loss, a batch size of 256, and a maximum of 100 epochs. Early stopping monitored the validation loss with a patience value of four epochs and restored the best model weights upon termination.

\subsection{Results and Discussion}

Table~\ref{tab:model_results} summarizes the performance of the evaluated ML and DL models on the independent testing dataset. Among the evaluated models, MLP achieved the best overall classification performance, with an accuracy of 90.17\%, a macro F1-score of 76.64\%, and a weighted F1-score of 86.82\%. LSTM achieved the second-highest performance in terms of accuracy and F1-score, with an accuracy of 88.87\%, a macro F1-score of 70.74\%, and a weighted F1-score of 84.58\%, followed by XGBoost and DT, with accuracies of 88.24\% and 87.75\%, respectively. Although DT achieved the highest macro precision of 92.05\%, its relatively low macro recall of 59.13\% indicates limited effectiveness in identifying samples across all traffic classes. In contrast, MLP achieved the highest macro recall of 76.33\%, reflecting a more balanced classification performance across the evaluated classes. NB exhibited the lowest overall performance, with an accuracy of 35.41\%, a macro F1-score of 54.07\%, and a weighted F1-score of 40.08\%.

\begin{figure}
    \centering
    \includegraphics[width=0.7\linewidth]{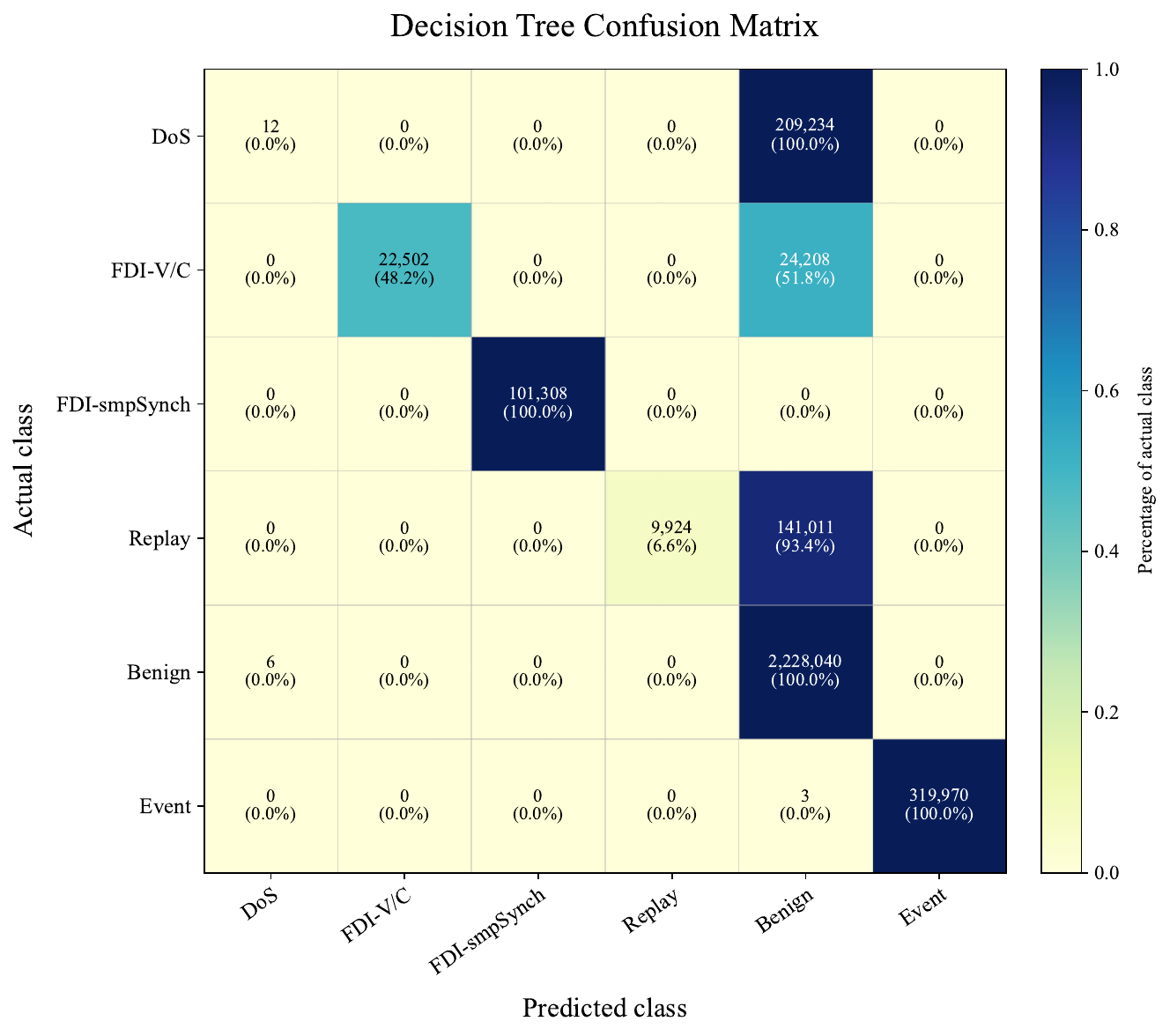}
    \caption{Decision Tree confusion matrix for six-class SV traffic classification.}
    \label{fig:decision_tree_confusion_matrix}
\end{figure}

\begin{figure}
    \centering
    \includegraphics[width=0.7\linewidth]{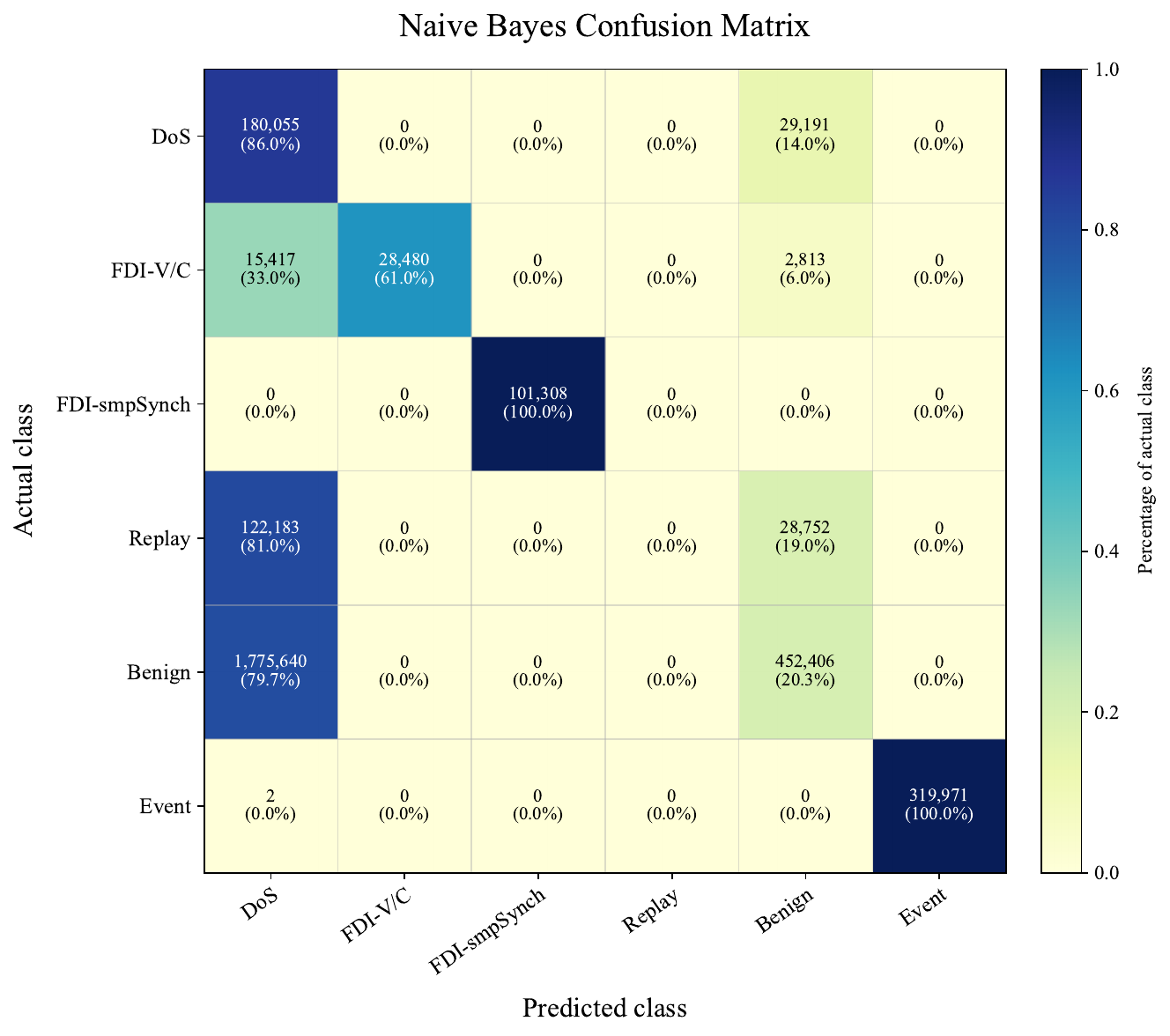}
    \caption{Naive Bayes confusion matrix for six-class SV traffic classification.}
    \label{fig:naive_bayes_confusion_matrix}
\end{figure}

\begin{figure}
    \centering
    \includegraphics[width=0.7\linewidth]{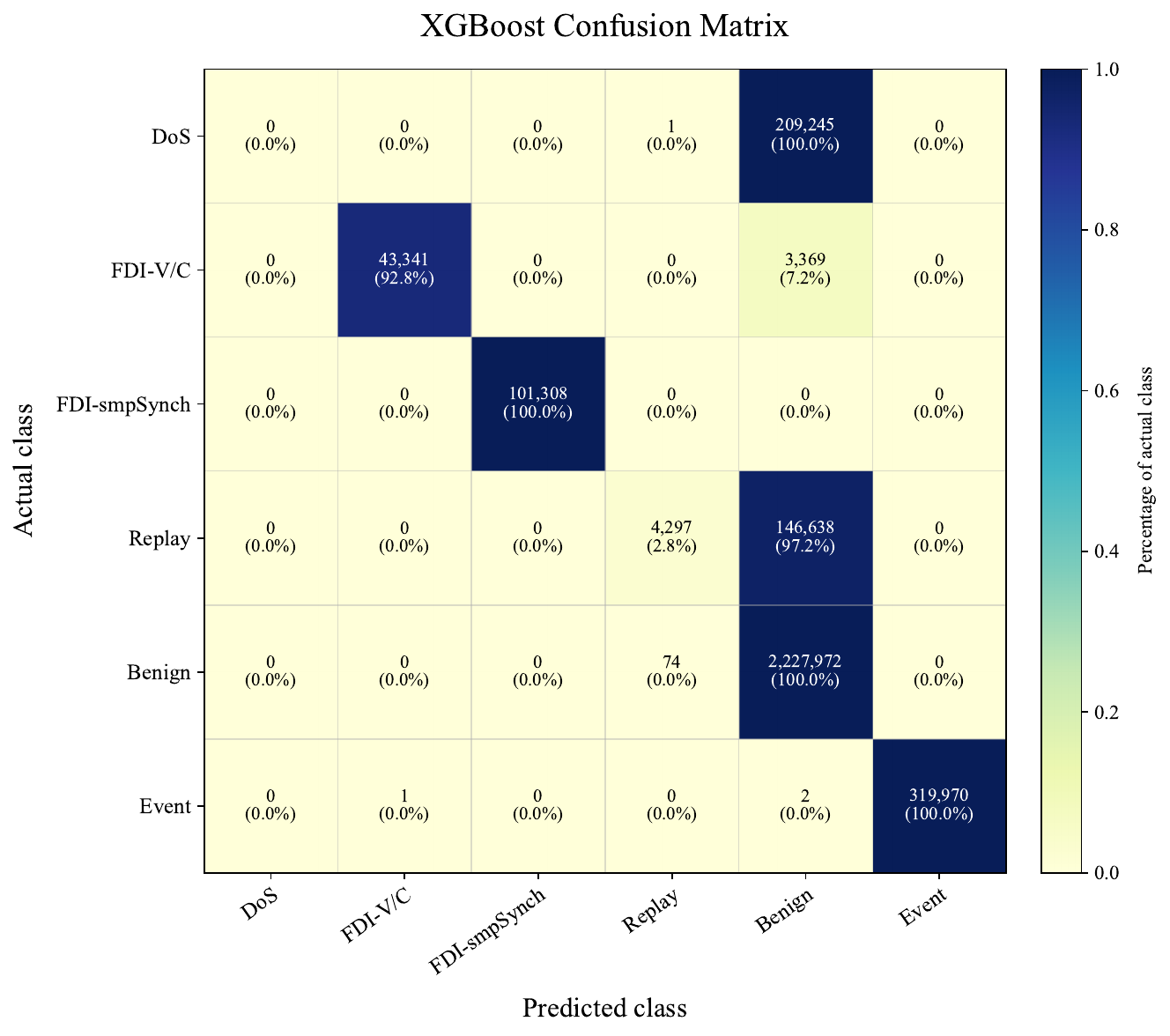}
    \caption{XGBoost confusion matrix for six-class SV traffic classification.}
    \label{fig:xgboost_confusion_matrix}
\end{figure}

\begin{figure}
    \centering
    \includegraphics[width=0.7\linewidth]{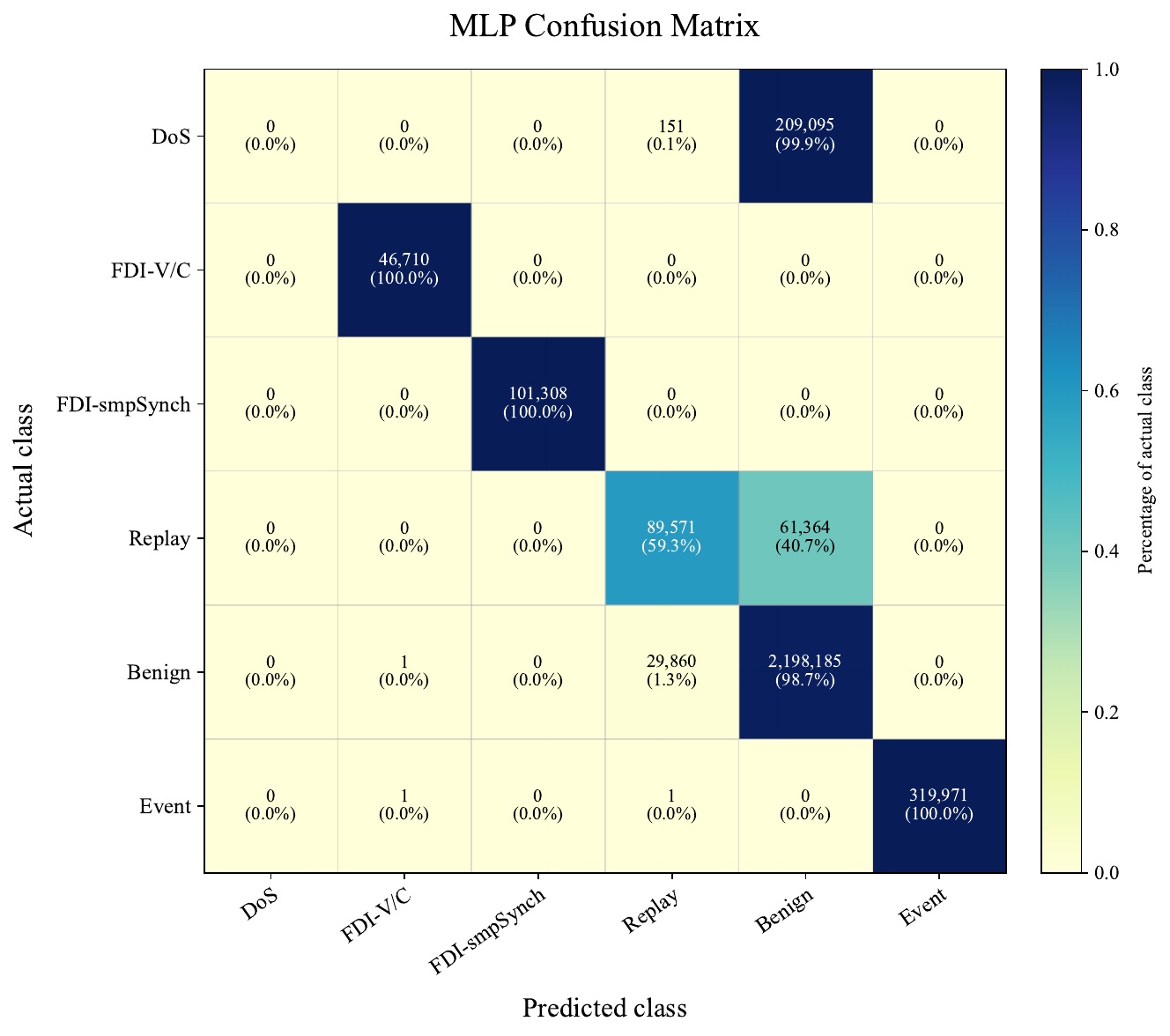}
    \caption{MLP confusion matrix for six-class SV traffic classification.}
    \label{fig:mlp_confusion_matrix}
\end{figure}

\begin{figure}
    \centering
    \includegraphics[width=0.7\linewidth]{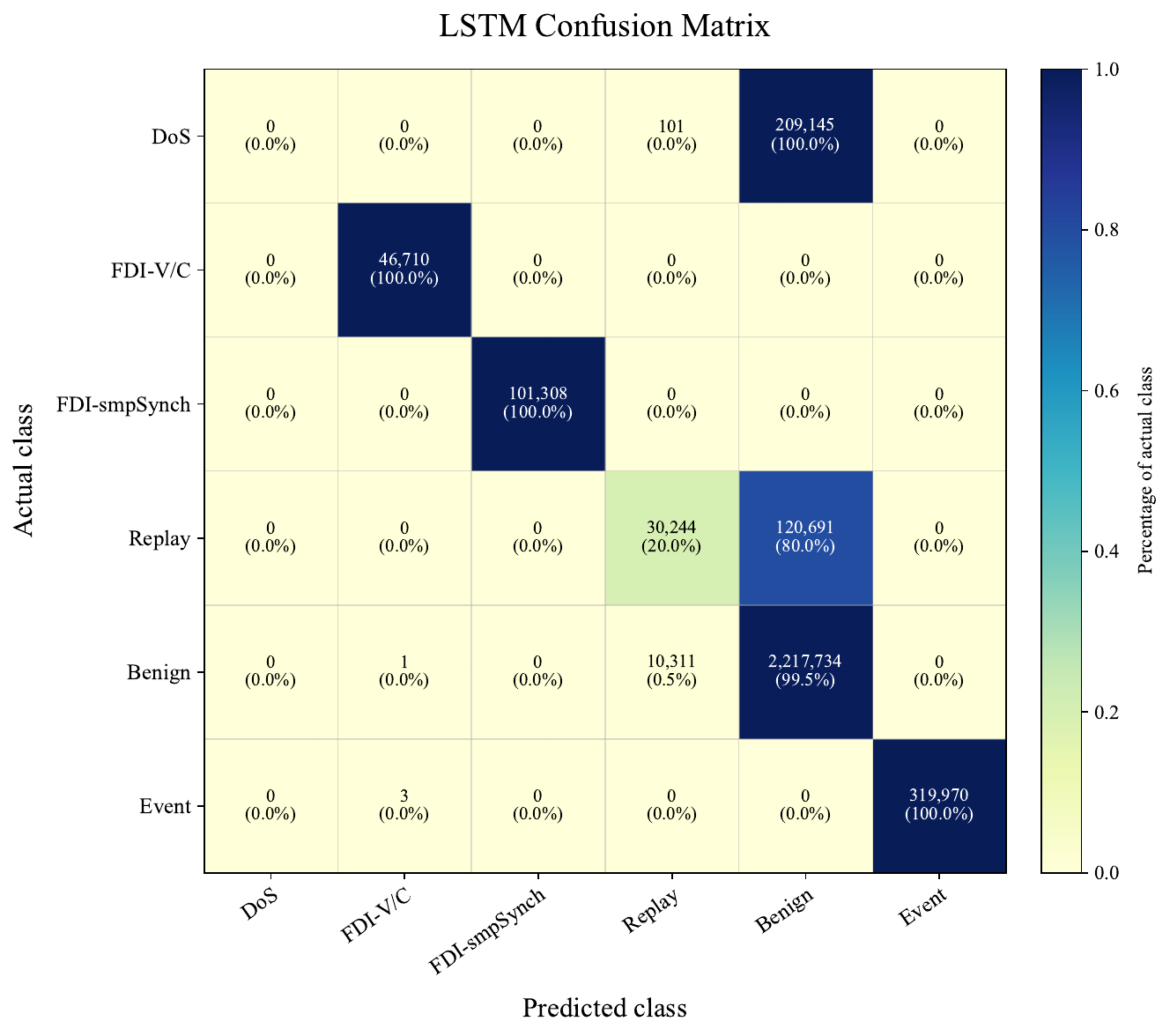}
    \caption{LSTM confusion matrix for six-class SV traffic classification.}
    \label{fig:lstm_confusion_matrix}
\end{figure}

Figures~\ref{fig:decision_tree_confusion_matrix}--\ref{fig:lstm_confusion_matrix} provide further insight into the class-level classification performance of the evaluated models. All five models achieved perfect recall for the FDI-smpSynch class and nearly perfect recall for the event class, demonstrating their ability to reliably identify these traffic patterns. For the FDI-Voltage-Current attack, both MLP and LSTM achieved a recall of 100\%, followed by XGBoost, NB, and DT, with recall values of 92.79\%, 60.97\%, and 48.17\%, respectively. Replay attacks proved more challenging, with MLP achieving the highest recall of 59.34\%, followed by LSTM, DT, and XGBoost, with recall values of 20.04\%, 6.58\%, and 2.85\%, respectively. Most misclassified Replay samples were assigned to the benign class by these four models, whereas NB failed to correctly classify any Replay samples.

DoS attacks represented the most challenging class for the majority of the evaluated models. MLP, LSTM, and XGBoost failed to correctly classify any DoS samples, while DT correctly classified only 12 out of 209,246 DoS samples, corresponding to a recall of approximately 0.01\%. In contrast, NB achieved a DoS recall of 86.05\%; however, this performance came at the expense of a substantial proportion of benign samples (79.69\%) being incorrectly classified as DoS attacks. These findings suggest that the feature representations employed in this study may provide insufficient discriminative information to reliably distinguish DoS traffic from benign traffic. 

From a computational perspective, NB required the shortest training time of 3.40 seconds, followed by DT and XGBoost, with training times of 241.25 and 284.35 seconds, respectively. The DL models required substantially longer training times, with LSTM and MLP requiring 2,811.37 and 4,991.21 seconds, respectively. Although MLP achieved the best overall classification performance, it also incurred the highest training cost. XGBoost achieved competitive overall accuracy while requiring approximately 17.55 times less training time than MLP. However, its limited detection performance for DoS and Replay attacks highlights the trade-off between classification effectiveness and computational efficiency.

Overall, the experimental results demonstrate that the proposed dataset presents a challenging multi-class intrusion detection problem. While FDI-smpSynch and event traffic can be reliably identified by all evaluated models, distinguishing DoS and Replay attacks from benign traffic remains particularly challenging. The superior macro F1-score achieved by MLP, together with its improved detection of FDI-Voltage-Current and Replay attacks, demonstrates the potential of DL-based approaches for learning discriminative representations of IEC~61850 process-bus traffic. 

\begin{table*}
\centering
\caption{Performance comparison of the evaluated multi-class classification models.}
\label{tab:model_results}
\resizebox{\textwidth}{!}{
\begin{tabular}{lcccccccc}
\hline
Model &
Accuracy &
Macro Precision &
Macro Recall &
Macro F1 &
Weighted Precision &
Weighted Recall &
Weighted F1 &
Training Time (s)\\
\hline

MLP &
90.17\% &
77.32\% &
76.33\% &
76.64\% &
83.93\% &
90.17\% &
86.82\% &
4991.21 \\

LSTM &
88.87\% &
76.91\% &
69.93\% &
70.74\% &
82.45\% &
88.87\% &
84.58\% &
2811.37 \\

XGBoost &
88.24\% &
80.73\% &
65.94\% &
65.72\% &
82.95\% &
88.24\% &
82.99\% &
284.35 \\

Decision Tree &
87.75\% &
92.05\% &
59.13\% &
61.60\% &
87.23\% &
87.75\% &
82.64\% &
241.25 \\

Naive Bayes &
35.41\% &
66.13\% &
61.22\% &
54.07\% &
80.17\% &
35.41\% &
40.08\% &
3.40 \\

\hline
\end{tabular}
}
\end{table*}

\section{Limitations and Future Directions}\label{sec:Limitations and Future Directions}

Although the proposed dataset provides a comprehensive collection of IEC 61850 SV traffic under both normal and attack conditions, several limitations should be acknowledged. First, the attack scenarios considered in this work are limited to the process level and primarily target the SV protocol. While GOOSE and MMS traffic were captured simultaneously during all experiments, no attacks were directly performed against these protocols, and the corresponding GOOSE and MMS packets were not labeled. Consequently, the current dataset is most suitable for studies focusing on SV-based intrusion detection and classification.

Future work will extend the dataset by incorporating attack scenarios targeting GOOSE and MMS communications at the bay and station levels. Furthermore, a unified labeling framework can be developed in which packets from all IEC 61850 protocols are labeled according to the active attack scenario. Such an approach would provide a holistic view of the cyber-physical behavior of the substation and enable the investigation of attack propagation and cross-protocol interactions. The resulting multi-protocol dataset would support the development of advanced detection and classification techniques that leverage information from the entire system rather than from a single protocol. In particular, graph-based approaches, such as Graph Neural Networks (GNNs), heterogeneous graph learning methods, and other system-level ML models, could benefit from the rich relationships among devices, protocols, and communication flows. This broader perspective has the potential to improve the detection of sophisticated attacks that may not be identifiable when individual protocols are analyzed in isolation.

\section{Conclusion}\label{sec:conclusion}

This paper presented a benchmark cybersecurity dataset generated from a realistic IEC 61850 digital substation testbed incorporating process, bay, and station level components. The developed environment integrates industry-grade devices from multiple vendors, supports SV, GOOSE, and MMS communications, and reproduces representative operational conditions encountered in modern digital substations. The dataset includes normal operating scenarios, electrical fault conditions, and multiple cyberattack scenarios aligned with the MITRE ATT\&CK framework for ICS, providing a comprehensive platform for cybersecurity research in OT environments.

The proposed dataset contributes a realistic and reproducible foundation for the development, evaluation, and comparison of cybersecurity solutions for IEC 61850-based digital substations. Beyond conventional intrusion detection approaches, the dataset can support future research in explainable artificial intelligence, anomaly detection, attack attribution, cyber-physical correlation analysis, and graph-based learning techniques. By making realistic operational, fault, and attack scenarios available within a unified framework, this work helps bridge the gap between academic cybersecurity research and practical digital substation environments.

A large-scale labeled SV dataset containing more than 10 million samples was generated and enriched with protocol-specific features suitable for ML and DL applications. In addition, synchronized GOOSE and MMS traffic traces were collected to preserve the broader communication context of the substation. Experimental evaluation using DT, NB, XGBoost, MLP, and LSTM models demonstrated the effectiveness of the dataset for multi-class attack classification. The results showed that FDI-smpSynch attack, FDI-Voltage-Current attack, and fault events can be detected with high accuracy, while DoS and Replay attacks remain challenging and therefore provide valuable benchmarks for future research.

The goal of this work is to establish a realistic and extensible benchmark environment for developing and validating cybersecurity solutions for IEC 61850-based digital substations. As a primary direction for future work, the current dataset will be extended by designing and implementing dedicated cyberattack scenarios targeting GOOSE and MMS communications, complementing the SV attack dataset presented in this study. This extension will enable more comprehensive multi-protocol cybersecurity analysis across the process, bay, and station levels. Future work will also investigate advanced detection approaches, including explainable AI, graph-based learning, and multi-protocol analysis that jointly considers SV, GOOSE, and MMS traffic. Ultimately, these efforts aim to support the development of more accurate, interpretable, and generalizable intrusion detection solutions that can be evaluated under realistic digital substation conditions.

\section*{Acknowledgments}
The authors graciously acknowledge the funding support from Canada Research Chair to Dr. Ghorbani, the Canadian Institute for Cybersecurity (CIC), and Atlantic Opportunities Agency (ACOA).

\section*{Data Availability}

The CIC-IEC-61850 dataset presented in this study is 
publicly available at 
\url{https://www.unb.ca/cic/datasets/cic-iec-61850.html}.


\bibliography{sn-bibliography}

\end{document}